\documentclass[aps, reprint, prfluids, onecolumn, superscriptaddress, floatfix]{revtex4-2}

\usepackage{amsmath, amssymb}
\usepackage{bm}%
\usepackage{xcolor}
\usepackage{graphicx}
\usepackage{relsize}
\usepackage{physics}
\usepackage{upgreek}
\usepackage[shortlabels]{enumitem}
\usepackage{siunitx} %
\DeclareSIUnit{\pixel}{px}
\DeclareSIUnit{\px}{px}
\DeclareSIUnit{\frame}{frame}
\DeclareSIUnit\litre{l} %
\usepackage{circledsteps}

\newlength{\figwidth}
\newcommand{\mach}{{M}}

\newcommand{\tadim}{{\ensuremath{t}}}
\newcommand{\xadim}{{\ensuremath{x}}}
\newcommand{\areaadim}{{\ensuremath{\alpha}}} %
\newcommand{\kadim}{{\ensuremath{k}}}
\newcommand{\omegaadim}{{\ensuremath{\omega}}}
\newcommand{\mucl}{{\ensuremath{\mu_{\text{cl}}}}}
\newcommand{\mutot}{{\ensuremath{\mu_{n}}}}%

\newcommand{\muadim}{{\ensuremath{\mu}}}
\newcommand{\mucladim}{{\ensuremath{\mucl}}}
\newcommand{\mutotadim}{{\ensuremath{\mutot}}}

\newcommand{\Badim}{{\ensuremath{B}}}

\newcommand{\kpp}{{\ensuremath{\kadim_{++}}}}
\newcommand{\kpm}{{\ensuremath{\kadim_{+-}}}}

\newcommand{\kmp}{{\ensuremath{\kadim_{-+}}}}

\newcommand{\tdim}{{\ensuremath{{t}}}}
\newcommand{\xdim}{{\ensuremath{{x}}}}
\newcommand{\areadim}{{\ensuremath{{\upsigma}}}} %
\newcommand{\zdim}{{\ensuremath{{z}}}}
\newcommand{\wdim}{{\ensuremath{{w}}}}
\newcommand{\udim}{{\ensuremath{{\vb{u}}}}}
\newcommand{\uxdim}{{\ensuremath{{u}}}}
\newcommand{\uzdim}{{\ensuremath{{v}}}}
\newcommand{\accdim}{{\ensuremath{\overline{f}}}}
\newcommand{\kappadim}{{\ensuremath{{\kappa}}}}
\newcommand{\omegadim}{{\ensuremath{\overline{\omega}}}}

\newcommand{\mudim}{{\ensuremath{\overline{\mu}}}}
\newcommand{\mucldim}{{\ensuremath{\overline{\mucl}}}}

\newcommand{\Bdim}{{\ensuremath{\overline{B}}}}

\newcommand{\Bdyn}{{\ensuremath{\Bdim_\text{d}}}} %
\newcommand{\Gammadyn}{{\ensuremath{\Gamma_\text{d}}}} %
\newcommand{\mucldyn}{{\ensuremath{\overline{\mu_{\text{cl,d}}}}}} %

\newcommand{\vcap}{{\ensuremath{v_\text{c}}}} %

\newcommand{\omegaT}{{\ensuremath{\omega_T}}}
\newcommand{\omegaL}{{\ensuremath{\omega_L}}}

\newcommand{\leftsemicirc}{{\put(3.5,2.5){\oval(4,4)[l]}\phantom{\circ}}}
\newcommand{\rightsemicirc}{{\put(1.5,2.5){\oval(4,4)[r]}\phantom{\circ}}}

\newcommand{\vunit}[1]{{\ensuremath{\vb{\hat{#1}}}}} %
\newcommand\bnabla{\boldsymbol{\nabla}}
\newcommand\bcdot{\boldsymbol{\cdot}}

\makeatletter
\newcommand*{\defeq}{\mathrel{\rlap{%
    \raisebox{0.3ex}{$\m@th\cdot$}}%
\raisebox{-0.3ex}{$\m@th\cdot$}}%
    =}
\newcommand*{\eqdef}{=\mathrel{\rlap{%
    \raisebox{0.3ex}{$\m@th\cdot$}}%
\raisebox{-0.3ex}{$\m@th\cdot$}}%
}
\makeatother

\newcommand{\eps}{{\ensuremath{\upepsilon}}} %

\usepackage{todonotes} %
\usepackage{soul}
\sethlcolor{orange}

\newcommand{\todohl}[2]{%
    \makeatletter\if@todonotes@disabled%
    #1%
    \else%
    \hl{#1}\todo{#2}%
    \fi\makeatother%
}

\colorlet{revision1color}{black}
\colorlet{revision2color}{black}

\newcommand{\revisecross}[1]{}

\begin{document}

\title{%
    Floquet analysis of meandering and pearling in liquid ropes
}

\author{Grégoire Le Lay}
\email{gregoirelelay@protonmail.com}
\author{François Gallaire}
\affiliation{%
    Laboratory of Fluid Mechanics and Instabilities, EPFL,\\
    CH-1015 Lausanne, Switzerland
}%

\date{\today}

\begin{abstract}
We consider liquid ropes: slender liquid structures that can, just like the more usual solid ropes, sustain waves.
A liquid rope is made by generating a rivulet flowing down a vertical Hele-Shaw cell.
This rivulet can sustain \textsl{transverse} waves, which deform its path, and \textsl{longitudinal} waves, which modulate its width
    [Le Lay and Daerr, Phys. Rev. Lett. \textbf{134}, 014001 (2025)].
    We show that a spatially uniform, time-periodic transverse forcing couples these two families parametrically,
    and we characterize the resulting instability by applying the Floquet theory to the linearized problem,
    without any assumption on the strength of the damping or the forcing amplitude.
    The stability picture of the system is entirely organized by the triadic resonance conditions
    $\omegaadim_0 = \pm\omegaT \pm \omegaL$, which create both unstable \textsl{tongues},
    and counter-intuitive \textsl{anti-tongues},
    inside which the forcing enhances the rivulet stability.
    The tongue of lowest threshold corresponds to the quasi-periodic pearl-necklace instability observed experimentally,
    and the computed threshold follows the measured one over the whole frequency range.
    Last, we consider rivulets that meander spontaneously in the absence of forcing.
    When the forcing amplitude is increased, the fastest-growing mode changes from meandering to pearling,
    either continuously or discontinuously depending on the excitation frequency.
    Both instabilities are thus described within the same framework, which allows for quantitative comparison.
\end{abstract}

\maketitle

\section{Introduction}\label{sec:intro}

We investigate the behavior of a \textsl{liquid rope}, in which fluid is constantly flowing along its axis.
This rope is formed by injecting liquid between two vertical glass plates that it perfectly wets, and that are separated by a small gap (a Hele-Shaw cell).
The fluid then forms a slender filament that bridges the gap and falls down under the influence of gravity: our liquid rope, also termed rivulet.
This filament is delimited on its sides by two menisci,
and capillarity acts on it as a restoring force towards the straight solution,
just like elasticity for a solid rope.
Two types of waves can propagate on this rivulet~\cite{lelay2025, lelay2026}:
transverse waves, which deform its path, just like regular rope oscillations,
and longitudinal waves, which modulate its width, akin to sound or density oscillations:
tt can only be observed on solid ropes if they are mode of very soft material~\cite{duval2026}.
In the absence of external forcing, these two types of waves do not interact, and viscosity tends to damp both of them.
One would then expect the rivulet to stay straight and to keep a constant width.
There are however two known situations in which it does not, and the rivulet is subjectto dynamical instabilities.

The first one is spontaneous meandering.
Above a critical internal flow speed, the path of the rivulet becomes sinuous,
while its width remains constant~\cite{anand1986, drenckhan2004-re1, drenckhan2007-re1, daerr2011}.
Only transverse waves are amplified, and they draw their energy from the mean flow through the friction of the menisci on the plates.
Daerr \textsl{et al.}~\cite{daerr2011} determined the threshold of this instability,
and its wavelength was recently shown to be selected by viscous bending,
i.e. by the resistance that the rivulet opposes to a change of its curvature~\cite{bending}.

The second one is the pearling instability,
which appears when the rivulet is moved sideways by a homogeneous acoustic forcing~\cite{lelay2025, lelay2026}.
Above a threshold amplitude, the path and the width are both modulated with the same wavelength,
and the rivulet takes the appearance of a pearl necklace.
In this case, neither type of wave is unstable on its own.
The forcing couples them, and they amplify one another when their frequencies and that of the forcing satisfy a triadic resonance condition.
The wavelength of the pattern then depends on the forcing frequency.

These two instabilities have so far been studied separately,
although both of them involve the transverse waves of the rivulet,
and both can be active at the same time.
Indeed, pearling was observed both below and above the meandering threshold~\cite{lelay2025},
on rivulets that meander spontaneously when they are not forced.
Such a rivulet is subject to a competition between two patterns that have, in general,
different wavelengths, with one involving a width modulation.
If the forced pattern can supplant the spontaneous one, then the forcing gives a way to impose the shape of the rivulet.
In order to answer, one needs to compare the growth rates of meanders and pearls on the same rivulet, using the same model.

The existing descriptions of the two instabilities do not allow for such a comparison.
In the case of meandering, the base state is a straight rivulet, which is steady,
and the growth rates are simply the eigenvalues of the linearized problem~\cite{bending}.
This approach fails for a forced rivulet, which oscillates as a whole:
the base state is then periodic in time, and so are the coefficients of the equations that govern its perturbations.
For this reason, pearling was only quantitatively described using a weakly nonlinear (WNL) expansion,
which assumes both weak damping and weak forcing~\cite{lelay2026}.
This approach correctly explains the selection of the wavelength and the phase-locking between the two waves,
and it predicts that the threshold amplitude decreases with the excitation frequency as $\omegaadim_0^{-3/2}$.
However, it only describes waves that are close to resonance, which is generally not the case of the meanders.
Moreover, the measured threshold departs from the predicted power law at high frequency, where it stops decreasing.
The resonance then selects short waves, on which viscous bending, absent from this description, should have a strong effect.

Floquet theory is well suited to overcome these limitations.
It extends the notion of eigenvalue to linear systems with time-periodic coefficients,
by defining Floquet exponents which play a similar role.
Their computation requires no assumption on the strength of the damping or on the amplitude of the forcing,
and it is the same whether or not the waves are resonant, and whether or not the unforced rivulet is stable.
Notably, when the forcing amplitude goes to zero, the growth rates given by Floquet theory reduce to those of the unforced rivulet.
Spontaneous meandering is thus already contained in the description of the forced rivulet, as its limit at zero forcing.
Meanders and pearls then appear on the same growth rate curve, where they can be compared quantitatively.

Applying Floquet theory to the rivulet is also interesting in itself.
In fluid mechanics, this method was notably used by Kumar and Tuckerman~\cite{kumar1994}
to compute the stability tongues of the Faraday instability~\cite{faraday1831, douady1990} for viscous fluids,
and it was since applied to Faraday waves in a Hele-Shaw cell~\cite{bongarzone2023-re1}.
In these systems, the forcing modulates the restoring force acting on a single type of wave,
which typically responds at half the forcing frequency.
Here, the forcing couples two types of waves that have different dispersion relations,
as is also the case in plasmas~\cite{nishikawa1968, liu1986parametric}.
A wave can then only resonate with a wave of the other type, and the usual subharmonic tongues are replaced
by tongues located where $\omegaadim_0 = \pm\omegaT\pm\omegaL$,
with $\omegaadim_0$, $\omegaT$ and $\omegaL$ the frequencies of the forcing and of the transverse and longitudinal waves.

The purpose of this paper is to describe meandering and pearling within a single framework,
by applying Floquet theory to a linear model of the rivulet that includes both viscous bending and acoustic forcing.
In section~\ref{sec:dyna}, we present the dynamical equations,
and the waves that propagate on the rivulet in the absence of forcing.
In section~\ref{sec:destab}, we introduce the Floquet framework and compute the stability tongues of the forced rivulet.
We show that, depending on the resonance, the forcing either destabilizes the rivulet
or makes it more stable than it is in the absence of forcing.
We also compare the computed instability threshold with existing measurements,
and attribute its saturation at high frequency to viscous bending.
In section~\ref{sec:mode}, we describe the structure of the unstable mode, and show that it is quasi-periodic.
Last, in section~\ref{sec:SM}, we consider rivulets that are above the meandering threshold,
and we determine which of the two instabilities grows the fastest,
depending on the frequency and amplitude of the forcing and on the flow speed.

\section{Model}\label{sec:dyna}

In this section, we detail the equations we adopt in order to describe the behavior of the rivulet,
and detail the underlying assumptions.
The model is one-dimensional: the rivulet is treated as a slender object,
whose state at a given vertical coordinate $x$ is described
by the position of its path $z$, its width $w$, and the cross-sectionally averaged velocity of the liquid $\vb{u}$.
All the physics of the transverse plane
(menisci shape, gapwise velocity profile, wetting properties)
is described into effective coefficients,
whose expressions are recalled below.

\subsection{Dynamical equations}

\begin{figure}[h]
    \centerline{\includegraphics[scale=1]{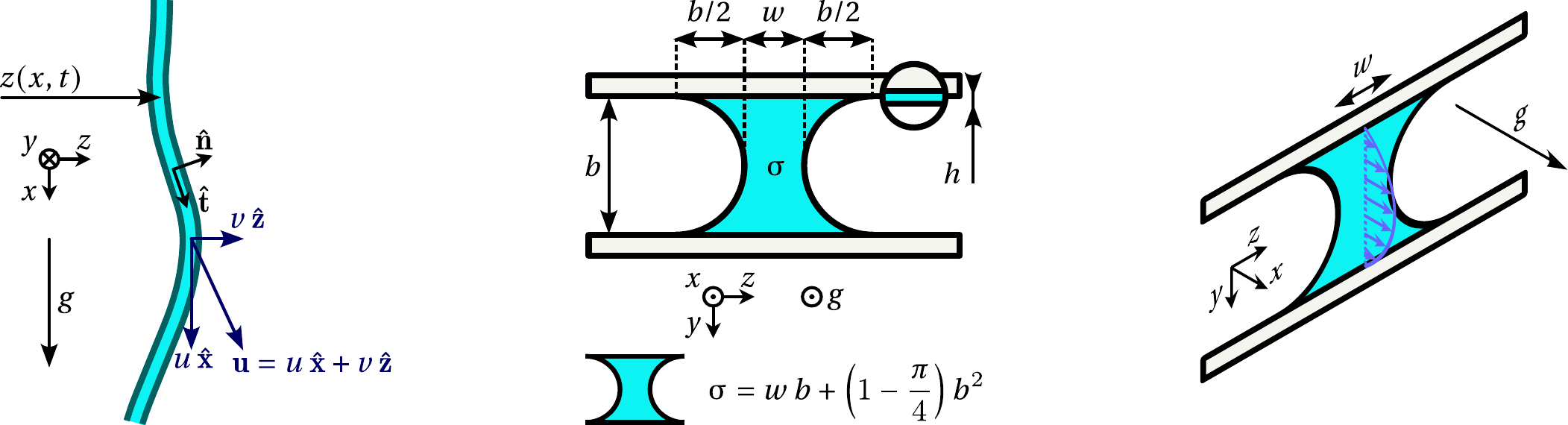}}
    \caption{
    (left) Notations used in this paper for the rivulet position and the fluid velocity:
    the path $\zdim(\xdim,\tdim)$ is the average of the positions of the two menisci,
    $\vunit{t}$ and $\vunit{n}$ are the unit tangent and normal to the path,
    and $\udim = \uxdim\vunit{x} + \uzdim\vunit{z}$ is the depth-averaged velocity of the liquid.
    Gravity $\vb{g}$ is aligned with $\vunit{x}$, pointing down along the plates.
    (center) Geometry of the rivulet cross-section:
    the liquid bridge of width $\wdim$ is closed by two menisci of radius $b/2$,
    hence the cross-sectional area $\areadim = \wdim\,b + (1-\pi/4)\,b^2$.
    (right) Parabolic (Poiseuille) flow profile across the gap, which is at the origin of the bulk friction $\mudim$
    and, through its coupling with the transverse motion, of the viscous bending of the rivulet.
    }
    \label{fig:drawing_notations}
\end{figure}

We adopt the following notations,
which are summarized on figure~\ref{fig:drawing_notations}.
The positions of the inner borders of the left and right menisci in the midplane between the glass plates
are noted $\zdim_\rightsemicirc(\xdim,\tdim)$ and $\zdim_\leftsemicirc(\xdim,\tdim)$,
respectively.
We then define the rivulet path $\zdim = (\zdim_\rightsemicirc +\zdim_\leftsemicirc)/2$ and width $\wdim = \abs{\zdim_\rightsemicirc -\zdim_\leftsemicirc}$.
At any given position $\xdim$, we define $\udim = \uxdim\, \vunit{x} + \uzdim\, \vunit{z}$, the instantaneous velocity of the rivulet,
which is the average of the three-dimensional velocity $\vb{v}_{3D}$ over the cross-section of the rivulet.

In the transverse plane (the $(y,z)$ plane),
the rivulet consists of a liquid bridge delimited by two menisci.
We make the assumption that the menisci stay semi-circular.
This is not rigorously true for fast transverse motions,
where the profile can be slightly deformed,
but since in our case the capillary number is always small,
we can safely assume that the transverse geometry of the rivulet is unchanging~\citep{park1984, lelay2025a}.
The cross-sectional area of the rivulet is then $\areadim = \wdim\, b + b^2 (1-\pi/4)$,
where $\wdim$ is again the width of the rivulet, and $b$ is the spacing between the plates.
Since $b$ is fixed, $\areadim$ and $\wdim$ carry exactly the same information.

Following the derivations of~\cite{bending} and~\cite{lelay2026},
we obtain the dynamical equation
\begin{align}
    \label{eq:nsvectoriel}
    \areadim (\partial_{\tdim} + \udim\bcdot \bnabla) \udim
    &= \areadim\, \vb{g} - \areadim\,\mudim\,\udim + \areadim\frac{\Gammadyn}{b} \grad \kappadim_w+
    \big(\Gammadyn\,\kappadim_z - \mucldyn\,\udim\bcdot\vunit{n} - \mudim\, \Bdyn\, \partial_{\xdim\xdim}(\partial_{\tdim} + \udim\bcdot\bnabla)\kappadim_z + \Pi\big)\,\vunit{n}
\end{align}
as well as the kinematic condition
\begin{align}
    \label{eq:condlimit}
    \dv{\zdim}{\tdim} = (\partial_{\tdim} + \udim\bcdot\bnabla)\zdim = \udim\bcdot \vunit{z}
\end{align}
and the system is closed by the mass conservation equation
\begin{align}
    \label{eq:masscons}
    \partial_{\tdim} \areadim + \bnabla \bcdot (\areadim\,\udim) = 0 \qqtext{or} (\partial_{\tdim} + \udim\bcdot\bnabla)\areadim = -\areadim \, \bnabla \bcdot \udim\ .
\end{align}

Coming back on~\eqref{eq:nsvectoriel}, let us quickly describe the different terms.
The left-hand side of the equation represents inertia,
with both a local and an advective acceleration being present.
Note that we set the prefactors before these terms to one for simplicity,
but that when searching for high-precision comparisons with experiments,
the more accurate coefficients derived by~\cite{ruyer-quil2001} might prove more relevant.

The right-hand side collects the forces per unit length acting on a slice of rivulet.
It is convenient to sort them by direction: the first three terms act along the rivulet,
the last group acts across it. The first term represents gravity,
as the rivulet is constantly falling down since the plates are vertical.
The second represents viscous friction due to the shear imposed by the parabolic velocity profile in the $y$ direction
(see figure~\ref{fig:drawing_notations}~(right)).
For a large rivulet, $\mudim \approx \mudim_\infty = 12 \nu / b^2$, where $\nu$ is the fluid kinematic viscosity.
This coefficient is a friction \textsl{rate}:
it is the inverse of the time $b^2/(12\nu)$ needed for the gap-wise diffusion of momentum,
and it is what fixes the terminal velocity of the rivulet $u_0 = g / \mudim$.
The third term represents the longitudinal pressure gradient created by the surface tension restoring force acting on an uneven rivulet:
a portion of rivulet which is wider than its neighbours bears a larger capillary pressure and pushes the liquid away from it, and \textsl{vice versa}.
It involves the rescaled surface tension $\Gammadyn = \frac{\pi\,\gamma\, b}{2\, \rho}$, where $\gamma$ is the liquid--air surface tension and $\rho$ the density,
as well as the width curvature $\kappadim_w \approx \partial_{\xdim\xdim}\wdim$.

The last term of~\eqref{eq:nsvectoriel} contains all normal forces acting on the rivulet in a parenthesis.
They are of four different natures.
First, there is the surface tension restoring force acting on a sinuous rivulet,
which involves $\kappadim_z \approx \partial_{\xdim\xdim}\zdim$.
It is the exact analogue of the restoring force of a stretched string,
with the same effective tension $\Gammadyn$ as above:
this is why a deformed path tends to straighten back, and why sinuous waves propagate.
Note that the quantity $\vcap^2 \defeq \Gammadyn / \areadim$ has the dimension of a squared velocity.
As we will see later,
$\Gammadyn$ plays for the rivulet the role that tension plays for a string,
and $\areadim$ the role of its linear mass density.
The next term represents contact-line friction,
with $\mucldyn \sim b^2 \mudim_\infty \sqrt{\frac{b}{h_\infty}}$,
which represents the penalization of the transverse movement of the menisci.
The important point for what follows is that this force is proportional to the velocity of the menisci \textsl{relative to the plates},
i.e.\ to $\udim\bcdot\vunit{n}$, and not to the velocity relative to the liquid (which is constantly flowing downwards).
This term is therefore not Galilean invariant, and it is the one ingredient allowing to distinguish
a wave travelling downstream from one travelling upstream.
The third term translates the effect of viscous bending,
with $\Bdyn = 24\, b^2\, \frac{\mudim_\infty}{\mudim} I_y$ and $I_y \approx b^4$,
which is the hydrodynamical analog to elastic bending forces on slender objects.
Here the ``elastic'' modulus is replaced by a viscosity and the curvature by a curvature \textsl{rate},
whence the $\partial_{\xdim\xdim}(\partial_{\tdim} + \udim\bcdot\bnabla)\kappadim_z$ structure of the term,
which is dissipative and not conservative~\cite{bending}.
This is the effect responsible, for example, for the buckling of liquid columns~\cite{buckmaster1973, lemerrer2012},
or the coiling of viscous filaments~\cite{ribe2017}.
Because of the two extra $\xdim$-derivatives,
bending dissipation is dominant for short-wavelength deformations:
it acts as a low-pass filter on the path of the rivulet.
Last, a normal force $\Pi$ can be created by a difference of pressure between the left and right sides of the cell.
This is the term through which the rivulet is acoustically forced.

\subsection{Perturbative development}

We adopt a perturbative approach,
with which we want to characterize the linear behavior of the system,
both in the spontaneous and forced regimes.
We use a small parameter $\eps$, so that $\uxdim = \uxdim_0 + \eps \uxdim_1 + \dots$,
and same with $\uzdim, \zdim, \wdim$, etc.
The zeroth order describes the rivulet as it is prepared (the base state):
straight, or swinging as a whole under the action of the forcing.
The first order here describes the modulations along $\xdim$, the characteristics and fate of which we want to determine.

In the absence of forcing, the base state is a straight rivulet ($\zdim_0=0$) of constant width $\wdim_0$,
and thus constant cross-sectional area $\areadim_0$.
This rivulet flows down under the effect of gravity: $\udim_0 \defeq (\uxdim_0=g/\mudim, \uzdim_0=0)_{(\vunit{x}, \vunit{z})}$.
The falling speed $u_0$ is simply the terminal velocity reached when gravity balances the Poiseuille friction.
The whole system is thus constantly advected downwards at speed $u_0$,
which is why it will later be of interest to place ourselves in this advected frame of reference.
Since the rivulet is constantly flowing, the system has to be fed liquid at the top continuously,
and is thus always in an out-of-equilibrium state.
When forcing is present, we suppose it is of order unity.
The forcing is homogeneous in space and harmonic in time,
i.e. $\Pi(\xdim,\tdim) = \Pi_0 e^{i \omegadim_0 \tdim}$.
The rivulet responds to this forcing by oscillating around $\zdim=0$ \textsl{as a whole},
and the base state around which we linearize the equations changes and becomes
$\zdim_0(\tdim) \defeq b A_0 \sin (\omegadim_0 \tdim)$ and
$\uzdim_0(\tdim) \defeq \partial_{\tdim} \zdim_0 = b \omegadim_0 A_0 \cos(\omegadim_0 \tdim)$.
The essential point is that the base state is now \textsl{time-periodic} instead of steady,
which is why it is relevant to use the Floquet framework in this study.
The amplitude of that swing, measured in units of the gap,
defines the dimensionless forcing amplitude $A_0$ used throughout the paper.
We also define the net normal force per unit mass that the menisci exert on the rivulet
\begin{align}
\accdim_0(\tdim) \defeq (\partial_{\tdim} + \mudim) \uzdim_0 = - \frac{\mucldyn}{\areadim_0} \uzdim_0 + \frac{\Pi_0}{\areadim_0}\ ,
\end{align}
this last equality being simply the dynamical equation~\eqref{eq:nsvectoriel} at order zero.
Note that $\accdim_0$, and not $\Pi_0$ itself, is the quantity that will enter the perturbation equations:
what the perturbations feel is not the applied pressure difference, but the \textsl{net} transverse acceleration of the base state,
i.e.\ the applied force minus what the menisci friction absorbs.
The other variables ($\uxdim_0$, $\wdim_0$, $\areadim_0$) are unchanged.

The linear equations can then be written in the matrix form:
\begin{equation}
    \label{eq:rawmatrix}
    \partial_{\tdim} \mqty( \uzdim_1 \\ \zdim_1 \\ \uxdim_1 \\ \areadim_1) =
    \mqty(
    -\uxdim_0\,\partial_{\xdim} - \mudim (1 + \Bdim \partial_{\xdim}^4) - \mucldim & \vcap^2\,\partial_{\xdim\xdim} + \mucldim \uxdim_0 \partial_{\xdim} & 0 & \frac{-1 }{{\areadim_0}}\,\accdim_0(\tdim) %
    \\%
    1 & - \uxdim_0\,\partial_{\xdim} & 0 & 0%
    \\ %
    0 & - \accdim_0(\tdim) \partial_{\xdim} & - \uxdim_0\,\partial_{\xdim} - \mudim & \frac{\areadim_0}{b^2}\,\vcap^2\,\partial_{\xdim}^3
    \\%
    0 & -\areadim_0 \uzdim_0(\tdim)\partial_{\xdim\xdim} & -\areadim_0\,\partial_{\xdim} & - \uxdim_0\,\partial_{\xdim} %
    )
    \mqty( \uzdim_1 \\ \zdim_1 \\ \uxdim_1 \\ \areadim_1
    )\ .
\end{equation}
where we used the notations $\vcap^2 \defeq \Gammadyn / \areadim_0$, $\Bdim \defeq \Bdyn / \areadim_0$, and $\mucldim \defeq \mucldyn / \areadim_0$.

The first two lines of~\eqref{eq:rawmatrix} are the transverse dynamics: the transverse velocity $\uzdim_1$ is driven by the curvature of the path ($\vcap^2 \partial_{\xdim\xdim}\zdim_1$)
and damped by the two frictions, while $\zdim_1$ simply integrates $\uzdim_1$.
The last two lines are the longitudinal dynamics: the streamwise velocity $\uxdim_1$ is driven by the gradient of the capillary pressure
($\propto \partial_{\xdim}^3 \areadim_1$) and damped by the bulk friction, while mass conservation converts the divergence of $\uxdim_1$ into a change of section $\areadim_1$.
In the absence of forcing, transverse and longitudinal effects do not interact:
the matrix is block-diagonal, and the two families of waves live independently.
The forcing enters \textsl{only} in the off-diagonal blocks,
through $\accdim_0(\tdim)$ and $\uzdim_0(\tdim)$, and its role is therefore to couple the two kinds of waves.

\subsection{Dimensionless formulation}

We choose to make the system dimensionless by using $\vcap$ as the typical velocity scale,
and $b$ as the typical length scale,
which sets $b/\vcap$ as the time scale.
The velocity $\vcap = \sqrt{\Gammadyn/\areadim_0}$ is the celerity of the transverse capillary waves of the rivulet,
the exact analogue of $\sqrt{T/\rho_\ell}$ for a string of tension $T$ and lineic mass $\rho_\ell$.
This typical velocity is the natural speed of the problem, and all the results below are more easily read when compared to it.
Furthermore, we can simplify the matrix~\eqref{eq:rawmatrix} by using a Galilean transformation,
in order to place ourselves in the frame of reference that is advected with the fluid at speed $\uxdim_0$,
which suppresses the $- \uxdim_0\,\partial_{\xdim}$ diagonal terms.
The new dimensionless time and space coordinates are then $\xadim \defeq (\xdim - \uxdim_0 \tdim) / b$ and $\tadim \defeq \tdim\, \vcap / b$.

There are then five dimensionless parameters in the problem.
\begin{itemize}
    \item The \textbf{capillary Mach number} $\mach = \uxdim_0 / \vcap$ which compares the advection speed to the celerity of transverse capillary waves.
    Note that when $\mach > 1$, the rivulet can become spontaneously unstable, as we will see later.
    When $\mach>1$, the fluid outruns the waves it emits, so that waves which propagate upstream in the frame of the fluid
    are nevertheless carried downstream in the frame of the laboratory,
    and can extract energy from the mean flow through the meniscus friction.
    \item The \textbf{dimensionless cross-sectional area} $\areaadim = \areadim_0 / b^2$ which is related to the aspect ratio of the rivulet,
    it can vary between $1-\pi/4$ ($\wdim=0$, maximally thin liquid bridge) and $+\infty$ (extremely large bridge),
    although when $\areaadim \gg 1$, the left and right interfaces of the rivulet become uncorrelated, and the modeling adopted here becomes inadequate.
    \item The \textbf{dimensionless bulk viscosity} $\muadim = \mudim\, b/ \vcap$ which represents the dimensionless attenuation rate of the waves.
    \item The \textbf{dimensionless meniscus friction} $\mucladim = \mucldim\, b/ \vcap$
    which is responsible for the asymmetry between propagating and counter-propagating transverse waves.
    \item The \textbf{dimensionless viscous bending modulus} $\Badim = \Bdim / b^4$ which translates the effects of viscous bending,
    namely the supplementary attenuation of transverse waves at high wavenumbers.
    Since bending enters through $\muadim \Badim \kadim^4$ while the ordinary friction enters through $\muadim$,
    $\Badim^{-1/4}$ is the wavenumber above which bending takes over as the dominant dissipation mechanism for the path of the rivulet.
\end{itemize}
In all graphical representations to follow, unless specified otherwise, we use the following values for these parameters,
chosen because they are close to typical experimental values:
$\mach = 0.75$, $\areaadim=0.5$, $\muadim = 0.05$, $\mucladim = 2\,\muadim$, $\Badim = 0.5$.

The dimensionless forcing angular frequency and forcing amplitude are then $\omegaadim_0$ and $A_0$,
so that the dimensionless displacement of the base state is
$A(\tadim) \defeq \zdim_0(\tdim) / b = A_0 \sin(\omegaadim_0 \tadim)$,
and the forcing terms are
\begin{align}
    \dot{A}(\tadim) = \frac{\uzdim_0(\tdim)}{\vcap} = A_0 \,\omegaadim_0 \cos(\omegaadim_0 \tadim) \qqtext{and}
    F_0(\tadim) \defeq \frac{\accdim_0(\tdim)\, b}{\vcap^2} = A_0 \,\omegaadim_0 \qty(\muadim \cos(\omegaadim_0 \tadim) - \omegaadim_0 \sin(\omegaadim_0 \tadim))
\end{align}
and the variables of interest are now $V = \uzdim_1 / \vcap$, $Z = \zdim_1 / b$,
$U = \uxdim_1 / \vcap$, and $W = \areadim_1 / b^2$.
Both forcing terms are proportional to $A_0\omegaadim_0$,
i.e.\ to the \textsl{velocity} of the swing rather than to its amplitude.
We can now write the dimensionless linear system
\begin{align}
    \partial_\tadim \mqty( V \\ Z \\ U \\ W ) =
    \mqty(
    - \mutotadim & \partial_\xadim^2 +\mucladim \mach \partial_\xadim & 0 & -\frac{F_0(\tadim)}{\areaadim}%
    \\%
    1 & 0 & 0 & 0%
    \\ %
    0 & -F_0(\tadim) \partial_\xadim & - \muadim & \areaadim\,\partial_\xadim^3
    \\%
    0 & -\areaadim\,\dot{A}(\tadim) \partial_\xadim^2& - \areaadim\,\partial_\xadim & 0 %
    )
    \mqty( V \\ Z \\ U \\ W )
    \ .
\end{align}
where in order to shorten the notations we defined $\mutotadim = \muadim  + \mucladim + \muadim \Badim \partial_\xadim^4$.

Last, we use a Fourier domain representation, substituting $\partial_\xadim$ with $-i\kadim$,
where $i$ is the imaginary unit and $\kadim$ is the dimensionless angular wavenumber.
The final system of equations we will study is then
\begin{align}
    \label{eq:floquetform}
    \dv{\tadim}\ket{\psi} = \mathcal{L}(\tadim) \ket\psi \qqtext{with} \ket\psi =\mqty( V \\ Z \\ U \\ W ) \qqtext{and}
    \mathcal{L}(\tadim) = \mqty(
    - \mutotadim & -\kadim^2 -i\kadim\,\mucladim \mach & 0 & -\frac{F_0(\tadim)}{\areaadim}%
    \\%
    1 & 0 & 0 & 0%
    \\ %
    0 & i \kadim\,F_0(\tadim) &  -\muadim & i\areaadim\,\kadim^3
    \\%
    0 & \kadim^2\,\areaadim\,\dot{A}(\tadim)& i \areaadim\,\kadim & 0 %
    )
\end{align}
Note that because the forcing is homogeneous in space,
all linearly coupled variables must share the same wavenumber.

\subsection{Behavior in the absence of forcing}

In order to better understand the mathematical behavior of our system,
let us first study what happens in the absence of external forcing ($F_0(\tadim)=\dot{A}(\tadim)=0$).
The evolution operator is then a block diagonal matrix
\begin{align}
    \mathcal{L}_0 =
    \mqty(
    \mathcal{L}_T & 0 \\
    0 & \mathcal{L}_L
    )
    \qqtext{with} \mathcal{L}_T \defeq \mqty(
    - \mutotadim & -k^2 - i\mucladim \mach k %
    \\%
    1 & 0
    )
    \qqtext{and}
    \mathcal{L}_L \defeq
    \mqty(
    - \muadim  & i\areaadim\,k^3
    \\%
    i \areaadim\,k & 0 %
    )
\end{align}

This decoupling allows one to distinguish between the transverse, or sinuous, $T$ waves,
and the longitudinal, or varicose, $L$ waves.
These two types of waves are represented by the top-left and bottom-right $2\times2$ blocks of the matrix $\mathcal{L}_0$, respectively.
Transverse waves correspond to deformation of the path $Z$ by the transverse speed $V$.
Longitudinal waves correspond to the change of width $W$ of the rivulet driven by the streamwise velocity variations $U$.
Each block can be seen as the matrix form of a damped harmonic oscillator, $\ddot{q} + 2\sigma \dot q + \omega^2 q = 0$,
which is why the eigenvalues below all have the familiar structure ``$-$ half the damping $\pm$ a square root''.
And because the damping is always real, the imaginary parts of each pair of eigenvalues are opposite.

\begin{figure}[h]
    \centerline{\includegraphics[scale=1]{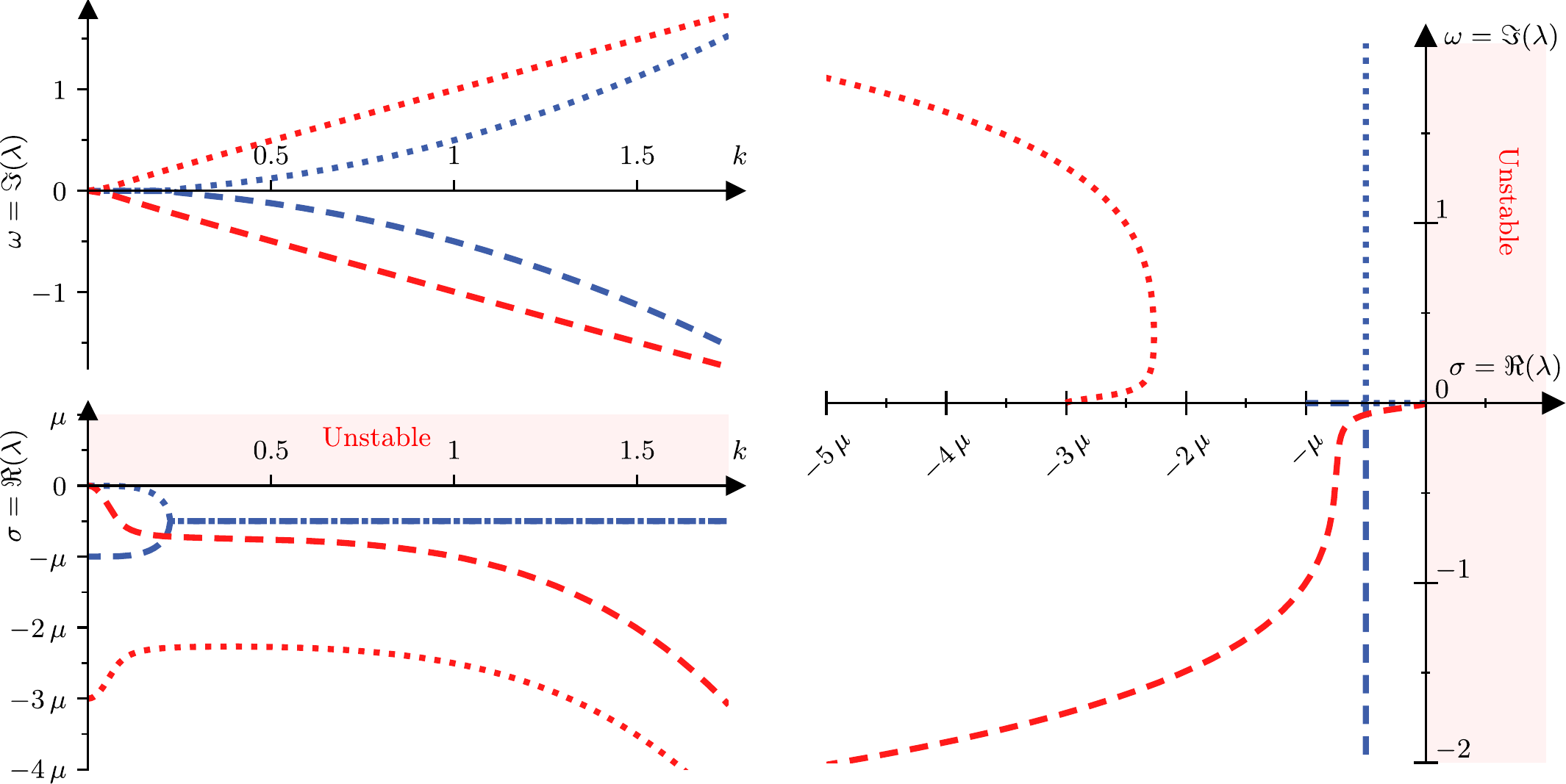}}
    \caption{
        Dispersion relations of the two families of waves supported by the unforced rivulet.
        (left) Angular frequency: the transverse waves (red) are almost non-dispersive ($\omegaT \simeq \kadim$),
        while the longitudinal ones (blue) are strongly dispersive ($\omegaL \simeq \areaadim \kadim^2$).
        The two curves cross at $\kadim = 1/\areaadim$, which is the wavenumber at which the two families share the same frequency.
        The pale red curve is the transverse branch computed without bending ($\Badim = 0$):
        bending bends the dispersion relation downwards at large $\kadim$.
        (right) Damping. The two transverse branches are split by the meniscus friction ($\sigma_T^+ \neq \sigma_T^-$, red solid and dashed),
        a splitting which is absent for the longitudinal branches (blue), for which $\sigma_L^\pm = -\muadim/2$ as soon as the waves propagate.
        The two vertical lines mark the two characteristic wavenumbers of the problem:
        $\sqrt{\muadim/(2\areaadim)}$, below which longitudinal waves are over-damped and do not propagate,
        and $\Badim^{-1/4}$, above which the dissipation of transverse waves is dominated by bending.
    }
    \label{fig:disprel_TL}
\end{figure}

Since $\mathcal{L}_0$ does not depend on time,
the solutions of~\eqref{eq:floquetform} are sums of exponentials $e^{\lambda \, \tadim}$ where the $\lambda$ are the eigenvalues of $\mathcal{L}_0$.
As $\mathcal{L}_0$ is block-diagonal, its eigenvalues are straightforward to obtain and are:
\begin{align}
    \label{eq:disprel}
    \lambda_T^{\pm} &\defeq \sigma^\pm_T \pm i \omega_T \defeq - \frac{\mutotadim}{2} \pm \sqrt{\qty(\frac{\mutotadim}{2})^2 - k^2 - i \mucladim \mach k}
&& \qqtext{and} &
    \lambda_L^{\pm} &\defeq \sigma^\pm_L \pm i \omega_L \defeq -\frac{\muadim}{2} \pm \sqrt{\qty(\frac{\muadim}{2})^2 - \areaadim^2\,k^4}
\end{align}
Each type of wave can thus support two branches ($+$ and $-$),
which for a propagating wave are the downstream- and upstream-travelling ones (in the frame of the fluid),
and for an over-damped wave are simply the fast- and slow-decaying ones.
On figure~\ref{fig:disprel_TL}, we plot the dispersion relation of both types of waves.
Let us comment on these dispersion relations.

\subsubsection{Transverse waves}

On the rivulet, transverse waves always propagate ($\omega_T \neq 0$ for $\kadim \neq 0$).
In the absence of damping ($\muadim=\mucladim=0$), the dispersion relation is simply $\omega_T^\text{inviscid} = \kadim$.
The propagation is non-attenuated ($\sigma_T^\pm = 0$) and non-dispersive.
This is the string-like behavior mentioned above:
the rivulet transports transverse deformations at the constant speed $\vcap$.

In the presence of damping, $\sigma^\pm_T$ depends on the direction of propagation.
This is because of the $i \kadim \mucladim \mach$ term which breaks the symmetry
between forward-propagating ($+$) and counter-propagating ($-$) waves.
In the weak damping limit the two branches read $\sigma_T^\pm \simeq -\tfrac{1}{2}\qty(\muadim + \mucladim(1\pm\mach) + \muadim\Badim \kadim^4)$,
which displays the splitting explicitly.
It is worth noting that this term is the only one in the whole problem which is odd in $\kadim$:
all other mechanisms are blind to the direction of propagation.

This asymmetry between the branches is thus a direct consequence of the meniscus friction.
Note that transverse waves that propagate forward are always more attenuated than counter-propagating waves.
Counter-propagating waves can even show negative attenuation (that is to say, amplification, with $\sigma_T^- > 0$) if $M > 1 + \frac{\mu}{\mucl}$:
this is the so-called spontaneous meandering~\cite{daerr2011}.
In this paper, we will always suppose that the rivulet is stable in the absence of forcing, that is to say $M < 1 + \frac{\mu}{\mucl}$,
except in section~\ref{sec:SM}.

At low wavenumbers, the bending friction of the rivulet has no effect on the propagation.
However, at high wavenumbers ($\kadim > \sqrt[4]{1/\Badim}$), dissipation is dominated by the effect of bending,
and one has \cite{bending}:
\begin{align}
    \sigma_{T}^{\pm} \approx \sigma_{T, \Badim=0}^{\pm} - \frac{\muadim}{2}\, \Badim\, \kadim^4\ .
\end{align}
Because of the steepness of this $\kadim^4$ law,
short-wavelength sinuous deformations of the rivulet are extremely expensive.
This is the reason why, in section~\ref{sec:destab},
the resonances located at large $\kadim$ are shown to be difficult to excite.

\subsubsection{Longitudinal waves}

At low wavenumbers ($\kadim < \sqrt{\muadim/(2\areaadim)}$),
longitudinal waves cannot propagate,
and are only present in the form of evanescent waves ($\omega_L = 0$, $\sigma_L^{\pm} < 0$).
Long-wavelength width modulations therefore do not oscillate, they simply relax.
When $\kadim > \sqrt{\muadim/(2\areaadim)}$, we have
\begin{align}
    \omega_L = \sqrt{\areaadim^2 \kadim^4 - \qty(\frac{\muadim}{2})^2 } \qqtext{and} \sigma_L^{\pm} = -\frac{\muadim}{2}
\end{align}
The propagation is dispersive, and the waves are attenuated at the same rate, regardless of their propagation direction.
In the inviscid limit, $\omegaL = \areaadim \kadim^2$:
the quadratic dispersion comes from the fact that the driving force is the \textsl{gradient}
of the capillary pressure ($\propto \kadim^3$), while mass conservation contributes one more power of $\kadim$.
Because longitudinal waves are dispersive, while transverse waves are not,
the two dispersion relations must cross, at $\kadim = \kadim_\times = 1/\areaadim$.

\section{Destabilization due to forcing}\label{sec:destab}

\subsection{Floquet framework}

When a periodic forcing of angular frequency $\omegaadim_0$ is applied to the system,
$\dot{A}$ and $F_0$ become nonzero functions of period $2\pi / \omegaadim_0$.
The evolution matrix $\mathcal{L}$ now varies with time,
and a closed-form solution for eq.~\eqref{eq:floquetform} can no longer be found.
This is the generic situation of parametric problems~\cite{nayfeh1979-re1}.
However, taking advantage of the periodicity of $\mathcal{L}(\tadim)$, we can now use the Floquet framework,
which allows us to state that the solutions of~\eqref{eq:floquetform} have the property
\begin{align}
    \ket{\psi(\tadim=2\pi/\omegaadim_0)} = \mathcal{M}\ket{ \psi(\tadim =0)}
\end{align}
where $\mathcal{M}$ corresponds to the \textsl{monodromy matrix} of the system,
the four eigenvalues of which are called the \textsl{Floquet multipliers} $\rho_i$.
The multipliers themselves can be written in the form $\rho_i = e^{\lambda_i \, 2\pi/\omegaadim_0}$,
where the $\lambda_i$ are the \textsl{Floquet exponents}.

Consequently, the perturbation can be expressed as
a weighted sum of the Floquet solutions $ e^{\lambda_i \tadim} \ket{P_i(\tadim)} $,
where the Floquet eigenmodes $\ket{P_i}$ are periodic vectors
that oscillate with angular frequency $\omegaadim_0$.
A Floquet solution is thus analogous to the eigensolution of a linear problem:
the Floquet eigenmodes $\ket{P_i}$ play the role of the eigenvectors,
while the Floquet exponents then play the role of the linear eigenvalues,
which characterize the long-term behavior of the system.
The Floquet solutions associated to a Floquet exponent of positive real part ($\Re(\lambda_i)> 0$, or equivalently $\abs{\rho_i} > 1$)
grow exponentially in time and correspond to unstable modes.
In contrast, the unperturbed situation will be said to be stable when all Floquet exponents have negative real parts ($\Re(\lambda_i)< 0$, or $\abs{\rho_i} < 1$).
The crossing happens when a Floquet exponent becomes purely imaginary (and the associated Floquet multiplier is thus of modulus one),
which corresponds to the marginal stability case.

Note that in the most traditional settings, the monodromy matrix is a real mapping,
which forces its eigenvalues to be either real,
or to come in complex-conjugate pairs~\cite{kumar1994}.
In our case, we kept the evolution operator complex,
in order to simplify both the notations and the graphical representations.
This is a consequence of having picked a single Fourier component $e^{-i\kadim \xadim}$:
to recover the spectrum of the real problem, one has to consider the union of the spectra at $\kadim$ and $-\kadim$.
Hence, the multipliers are no longer necessarily pairs of conjugates.

In order to assess the effect of the forcing, we thus compute the values of the Floquet exponents $\lambda$ associated with a triplet $(\omegaadim_0, \kadim, A_0)$,
all other parameters being fixed.
There are two main techniques to compute these exponents.

\subsubsection{Monodromy computation}

To find the Floquet exponents, the simplest way is to integrate the differential system
\begin{align}
    \dv{\Phi}{\tadim}  = \mathcal{L}(\tadim) {\Phi} \qqtext{with} {\Phi}(\tadim=0) = \mathcal{I}_4 \qqtext{between $\tadim=0$ and $\tadim = 2\pi/\omegaadim_0$}
\end{align}
in order to directly obtain ${\Phi}(2\pi/\omegaadim_0)$ which is the monodromy matrix $\mathcal{M}$.
In practice, this amounts to propagating four independent initial conditions over one forcing period.
This is the simplest method, which requires the least analytical development.

\subsubsection{Floquet--Fourier approach}
When the forcing is harmonic,
it can be advantageous to write the Fourier decomposition of the Floquet solution in order to
compute the exponents.
This approach, sometimes termed Hill's method,
can notably be used to tackle the Faraday instability~\cite{kumar1994, bongarzone2022}.

The main idea is, for a given Floquet exponent $\lambda$, to write the corresponding Floquet solution in the form of a Fourier series
\begin{align}
    \ket{\psi(t)} = e^{\lambda \tadim} \ket{P(t)} = e^{\lambda \tadim} \sum_{n=-\infty}^{\infty} e^{i n \omegaadim_0 \tadim}  \ket{P_n}
\end{align}
Since the forcing is harmonic, the time evolution operator can be written
$\mathcal{L}(t) = \mathcal{L}_0 + \mathcal{L}_+ e^{  i \omegaadim_0 \tadim}  + \mathcal{L}_- e^{- i \omegaadim_0 \tadim}$.
Then, $\lambda$ is a solution of $\lambda \ket{P_n} = (\mathcal{L}_0 - i n \omegaadim_0) \ket{P_n} + \mathcal{L}_+\ket{P_{n-1}} + \mathcal{L}_-\ket{P_{n+1}}$.
After truncating the system to only keep the $N$ first harmonics,
$\lambda$ can be computed since it corresponds to the eigenvalue of a block-tridiagonal matrix of size $4(2N+1)$:
\newcommand{\Lz}{\mathcal{L}_0}
\newcommand{\Lp}{\mathcal{L}_+}
\newcommand{\Lm}{\mathcal{L}_-}
\begin{align}
  H=\begin{pmatrix}
    \ddots & \ddots &        &        &        \\
    \Lp & \Lz+i\omega_0 & \Lm &      &        \\
        & \Lp & \Lz & \Lm &                     \\
        &     & \Lp & \Lz-i\omega_0 & \Lm     \\
        &     &     & \ddots & \ddots
  \end{pmatrix}.
\end{align}

In our case, the computation can be simplified by taking advantage of the bipartite structure of the system.
Indeed, defining $T = \mqty(V \\ Z)$ and $L = \mqty(U \\ W)$, one can write

\begin{align}
    \mqty(T \\ L) &= e^{\lambda \tadim} \sum_{n=-\infty}^{\infty} e^{i n \omegaadim_0 \tadim}  \mqty(T_n \\ L_n)
    \\
    \qqtext{and}
    \\
    \dv{\tadim}\mqty(T \\ L) &=
    \qty[\mathcal{L}_0 + \mathcal{L}_+ e^{  i \omegaadim_0 \tadim}  + \mathcal{L}_- e^{- i \omegaadim_0 \tadim} ] \mqty(T \\ L)
    \\
    &= \qty[\mqty(\mathcal{L}_T & 0\\0 & \mathcal{L}_L)
    + \mqty(0 & \mathcal{L}_{TL}^+ \\ \mathcal{L}_{LT}^+ & 0)e^{  i \omegaadim_0 \tadim}
    + \mqty(0 & \mathcal{L}_{TL}^- \\ \mathcal{L}_{LT}^- & 0)e^{- i \omegaadim_0 \tadim}] \mqty(T \\ L)
\end{align}
Since the forcing only couples $T_n$ to $L_{n\pm1}$,
the $T_n$ with $n$ odd only interact with the $L_n$ with $n$ even, and \textsl{vice versa}.
\newcommand{\cA}[1]{\textcolor{blue}{#1}}   %
\newcommand{\cB}[1]{\textcolor{red}{#1}}    %
\newcommand{\LT}{\mathcal{L}_T}
\newcommand{\LL}{\mathcal{L}_L}

Ordering the unknowns harmonic by harmonic,
$\qty(\dots,\, \cA{T_{-1}},\, \cB{L_{-1}},\, \cB{T_0},\, \cA{L_0},\, \cA{T_1},\, \cB{L_1},\, \dots)$,
the matrix reads
{\renewcommand{\arraystretch}{1.35}
\begin{align}
  H=\begin{pmatrix}
    \ddots & \ddots & & & & & & \\
    \cA{\cdots} & \cA{\LT + i\omegaadim_0} & 0 & 0 & \cA{\mathcal{L}_{TL}^-} & 0 & 0 & \\
    \cB{\cdots} & 0 & \cB{\LL + i\omegaadim_0} & \cB{\mathcal{L}_{LT}^-} & 0 & 0 & 0 & \\
     & 0 & \cB{\mathcal{L}_{TL}^+} & \cB{\LT} & 0 & 0 & \cB{\mathcal{L}_{TL}^-} & \\
     & \cA{\mathcal{L}_{LT}^+} & 0 & 0 & \cA{\LL} & \cA{\mathcal{L}_{LT}^-} & 0 & \\
     & 0 & 0 & 0 & \cA{\mathcal{L}_{TL}^+} & \cA{\LT - i\omegaadim_0} & 0 & \cA{\cdots} \\
     & 0 & 0 & \cB{\mathcal{L}_{LT}^+} & 0 & 0 & \cB{\LL - i\omegaadim_0} & \cB{\cdots} \\
     & & & & & & \ddots & \ddots
  \end{pmatrix}.
\end{align}}
Blue entries only couple blue unknowns ($T$ on odd $n$, $L$ on even $n$),
and red entries only red ones.
For a given truncation order $N$,
the matrix $H$ can thus be split into two independent blocks,
each containing every Floquet exponent.
This divides by two the size of the working matrix,
thus dividing by $\sim$8 the computational cost of the diagonalization.

\subsection{Effect of the external forcing}

We saw that in the absence of external forcing,
the system supports two types of waves, transverse and longitudinal,
that propagate independently.
When the forcing is active ($A_0 \neq 0$),
it appears mathematically in the anti-diagonal blocks of the matrix $\mathcal{L}(\tadim)$~\eqref{eq:floquetform}.
The role of the forcing is thus essentially to couple the two types of waves to one another.
Hence, the forcing is responsible for mutual amplification (or shared attenuation) if this interaction between the waves is resonant.

\begin{figure}[h]
    \centerline{\includegraphics[scale=1]{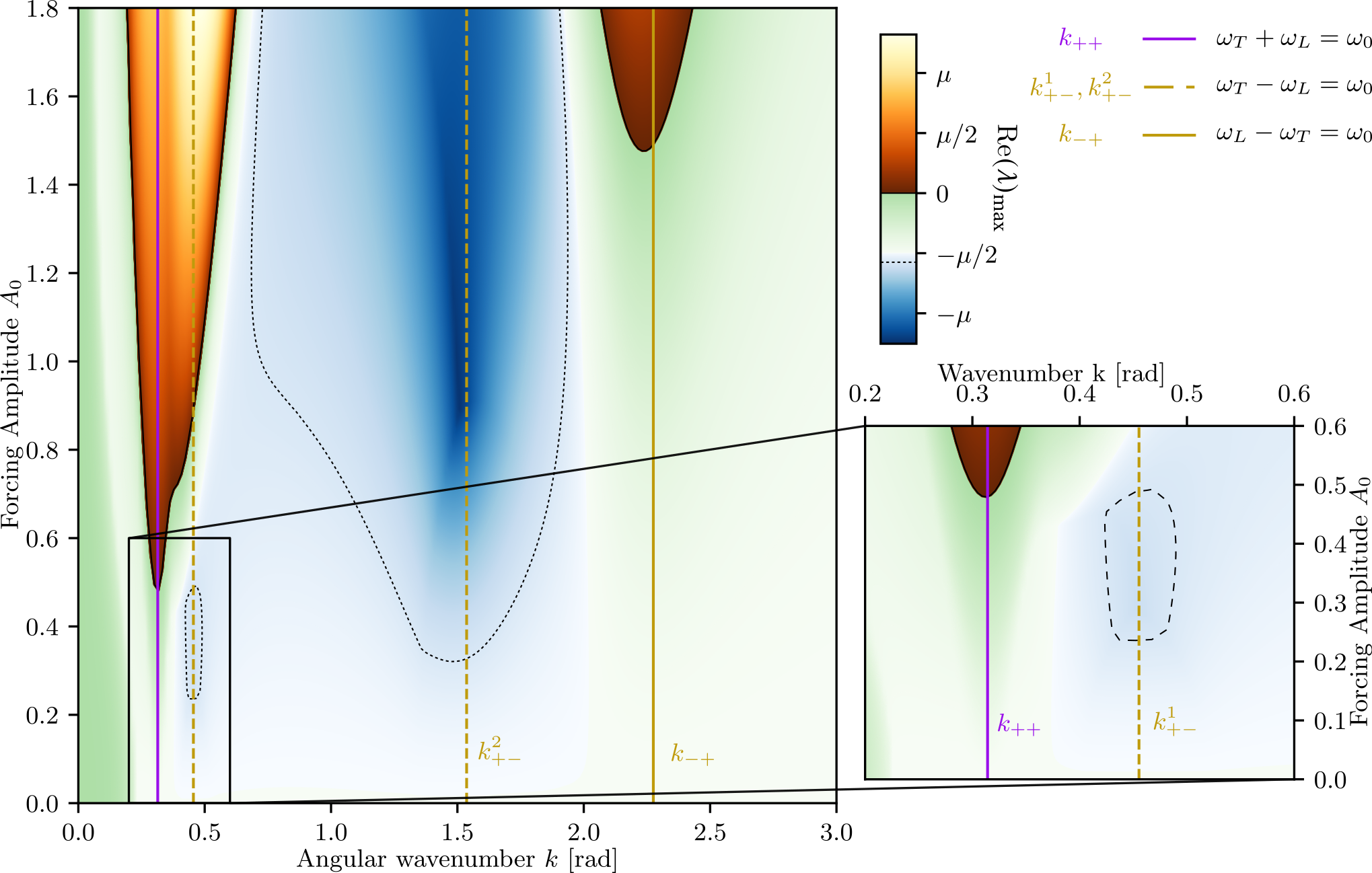}}
    \caption{
        Floquet tongues in the $(\kadim, A_0)$ plane for $\omega_0 = 0.35$.
        The color indicates the largest real part of the Floquet exponents.
        A continuous black line is shown for the marginal states, separating positive from negative values.
        A dotted black line circles regions which are over-attenuated ($\Re(\lambda_\text{max}) < -\muadim/2$),
        i.e.\ regions in which the forcing damps the rivulet more than the unforced dissipation does.
        Vertical colored lines indicate the wavenumbers at which the three triadic resonance conditions are met,
        as shown on figure~\ref{fig:rescond} (right): $\kpp$ (purple, sum resonance $\omegaT+\omegaL$),
        $k_{+-}^{1,2}$ (dashed gold, difference resonance $\omegaT-\omegaL$),
        and $\kmp$ (gold, difference resonance $\omegaL-\omegaT$).
        The inset is a magnification of the low-amplitude region around the first two of them:
        the first tongue emerges at $A_0 \simeq 0.5$,
        while the anti-tongue at $k_{+-}^{1}$ is only visible at lower amplitudes.
    }
    \label{fig:tongues_kZ}
\end{figure}

Let us place ourselves at a given excitation frequency $\omegaadim_0$ and compute
the largest real part of the Floquet exponents in the plane $(\kadim, A_0)$.
The result of this computation is shown on figure~\ref{fig:tongues_kZ}.

On figure~\ref{fig:tongues_kZ}, we can observe the largest real part of the Floquet exponents for a given forcing frequency.
There are four remarkable regions on the graph, which correspond to Floquet ``tongues''.
Two of them are unstable (brown to yellow), and two are ``super-stable'',
in the sense that they correspond to over-attenuated regions where the forcing causes damping to be \textsl{stronger} than in the unforced case.
Everywhere else, the exponent is hardly affected by the forcing:
parametric coupling is a resonant effect,
and it is only felt in narrow bands of wavenumbers.

\begin{figure}[h]
    \centerline{\includegraphics[width=\textwidth]{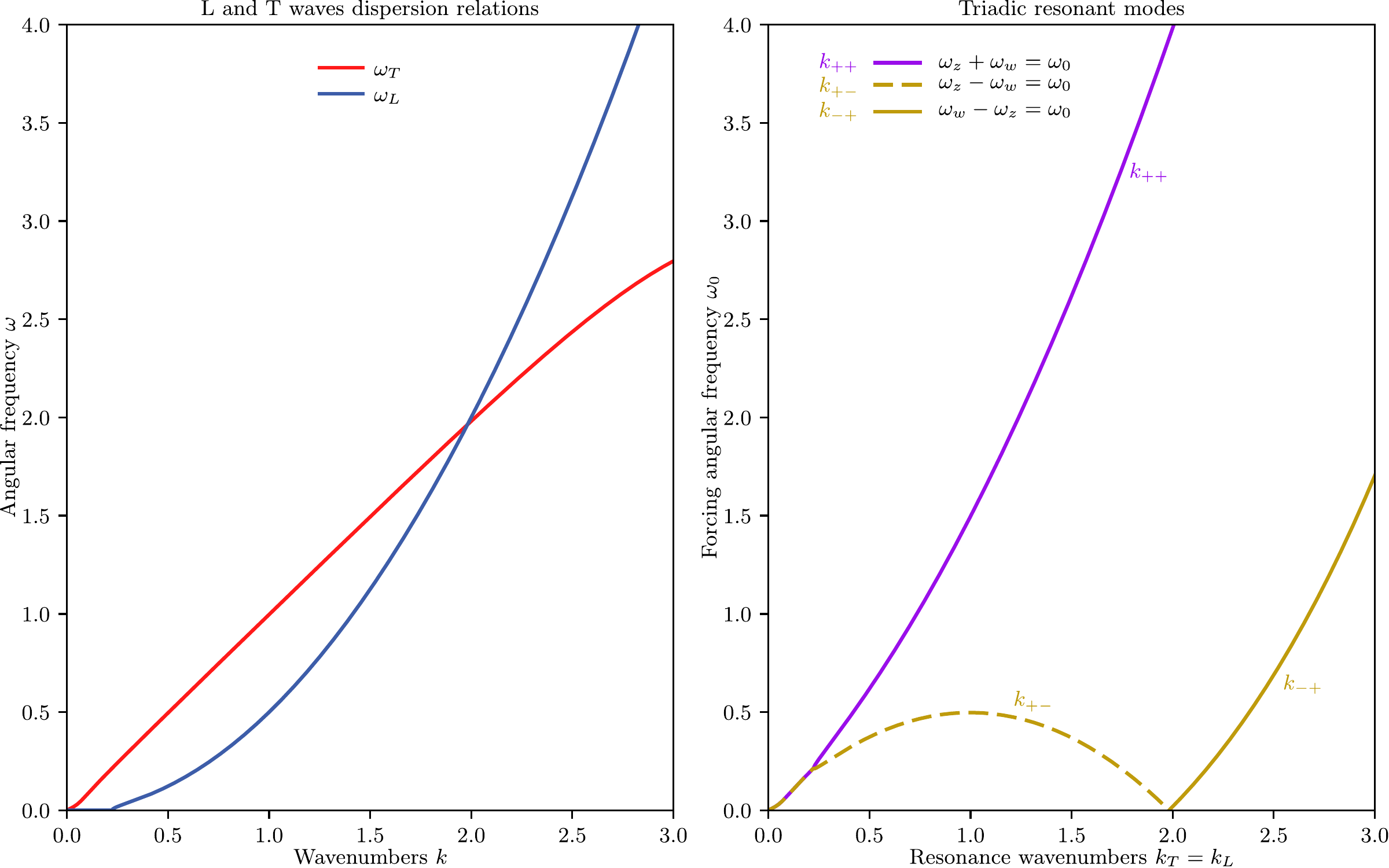}}
    \caption{
        (left): dispersion relations of transverse (red) and longitudinal (blue) waves,
        in the presence of viscous damping.
        The two branches cross at $\kadim_\times = 1/\areaadim$,
        where a transverse and a longitudinal wave of the same wavenumber also share the same frequency.
    (right): Existence condition for triadic resonant modes.
        Since the forcing carries no wavenumber, the two waves must share the same $\kadim$,
        and the resonance selects the wavenumbers at which one of the three combinations $\omegaT+\omegaL$,
        $\omegaT-\omegaL$ or $\omegaL-\omegaT$
        equals the forcing frequency $\omegaadim_0$.
        Reading the graph horizontally at a given $\omegaadim_0$
        thus gives the resonant wavenumbers,
        i.e.\ the vertical lines of figure~\ref{fig:tongues_kZ}.
        The sum branch (purple) and the branch $\omegaL - \omegaT$ (gold)
        are monotonic and always provide exactly one solution (respectively $k_{++}$ and $k_{-+}$),
        the branch $\omegaT-\omegaL$ (dashed gold) is non-monotonic,
        culminates at $\omegaadim_0 = 1/(4\areaadim)$ for $\kadim = 1/(2\areaadim)$,
        and thus provides two solutions below that frequency ($k_{+-}^{1,2}$) and none above.
    }
    \label{fig:rescond}
\end{figure}

To understand the localization and nature of each of these tongues,
a first step is to remark that they all take place at wavenumbers for which simple algebraic relations hold between the frequency of the forcing,
that of the transverse waves, and that of the longitudinal waves.
Indeed, the forcing effect is stronger where a \textsl{triadic resonance condition} $\omega_0 = \pm \omegaT \pm \omegaL$ is verified~\cite{lelay2025, lelay2026}.
These conditions are shown on figure~\ref{fig:rescond}.
Note the absence of any tongue at $\omegaadim_0 = 2\omegaT$ or $\omegaadim_0 = 2\omegaL$,
which would correspond to \textsl{subharmonic} resonances, akin to the Faraday instability case.
They do not appear here, because of the block-antidiagonal structure of the coupling:
the forcing never couples a wave to another wave of the \textsl{same} kind,
so a single wave family (transverse or longitudinal) cannot resonate with itself.

The resonance mechanism can be summarized as follows.
Near a resonance, two of the four modes interact coherently,
and their slowly varying amplitudes obey
\begin{align}
    \dot{A}_T &= \sigma_T A_T + c_{TL} A_L
    \\
    \dot{A}_L &= c_{LT} A_T + \sigma_L A_L
\end{align}
where $c_{TL}$ and $c_{LT}$ are coupling coefficients, which grow with $A_0$.
The growth rate of the pair of modes is then $\tfrac{1}{2}(\sigma_T+\sigma_L) \pm \sqrt{\tfrac{1}{4}(\sigma_T-\sigma_L)^2 + c_{LT}c_{TL}}$.
If the product $c_{LT}c_{TL}$ is positive, the forcing produces an amplification,
and the pair becomes unstable as soon as $c_{LT}c_{TL} > \sigma_T\sigma_L$, generating an instability tongue.
If it is negative, no amplification is possible,
the two rates are pushed towards their common mean $\tfrac{1}{2}(\sigma_T+\sigma_L)$,
and the least damped of the two ends up \textsl{more} damped than it was, creating an ``anti-tongue''.

\begin{figure}[h!!]
    \centerline{\includegraphics[scale=1]{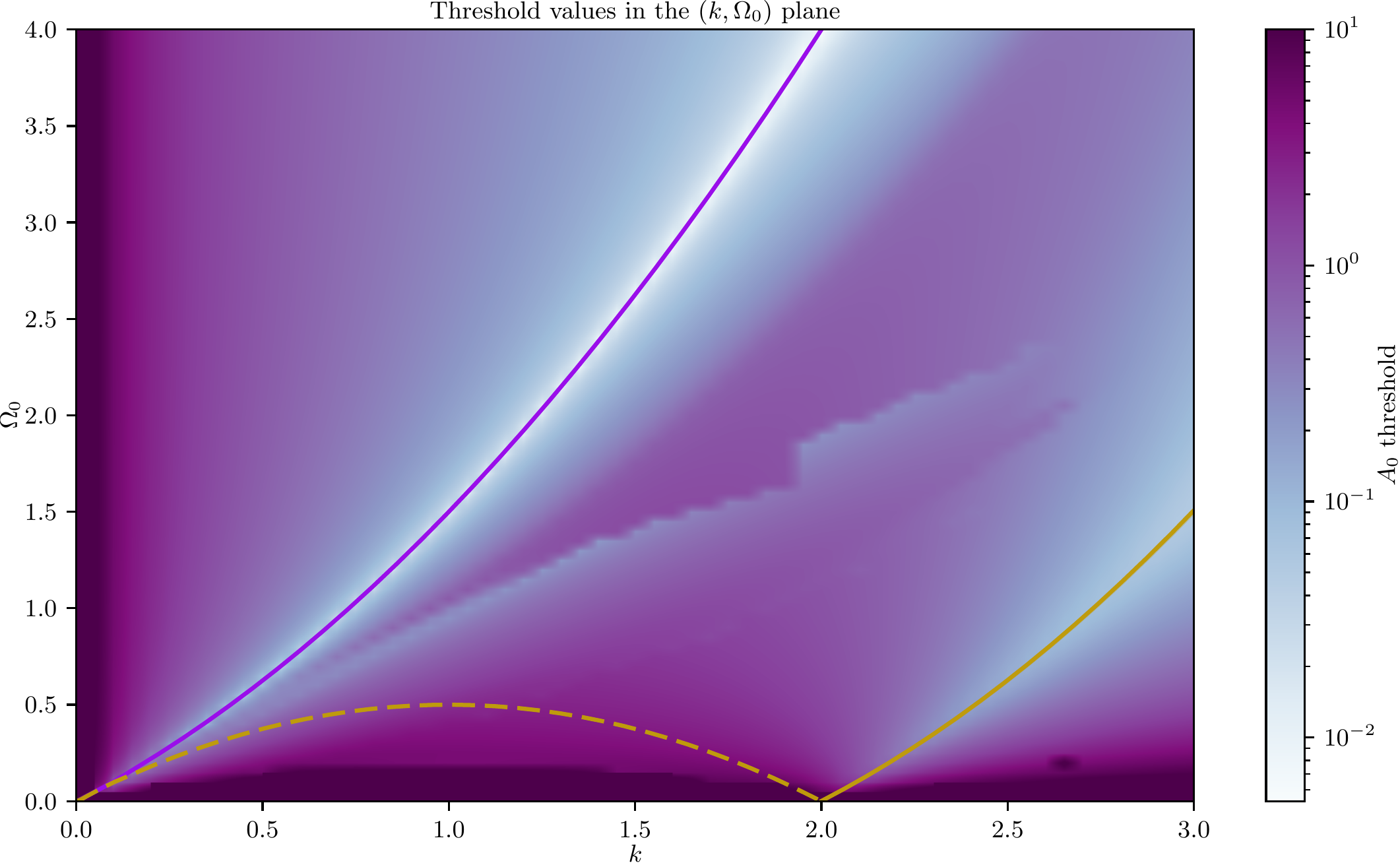}}
    \caption{
        Threshold forcing amplitude $A_0$ required to destabilize the rivulet, in the $(\kadim, \Omega_0)$ plane,
        obtained by computing the Floquet exponents at each point.
        The dispersion relations of the problem appear as the valleys of this landscape:
        the triadic resonance conditions of figure~\ref{fig:rescond} are superimposed as solid and dashed lines and follow them exactly.
        The first tongue (purple) is the cheapest to excite at every frequency, which is why it is the one observed experimentally,
        the branch $\omegaL-\omegaT$ (gold) requires forcing amplitudes several times larger.
    }
    \label{fig:disprel_byfloq}
\end{figure}

The first resonance corresponds to the relation $\omega_0 = \omegaT + \omegaL$,
and is met at $k = \kpp$.
It is the resonance for which the pearl necklace instability is observed experimentally~\cite{lelay2026}.
Indeed, it is the tongue that displays the lowest amplitude threshold and thus the first to be exponentially
amplified when the forcing is turned on progressively.
This can be checked by looking at supp. fig.~\ref{fig:disprel_byfloq}.
This tongue is also the one identified as amplified in the WNL framework~\cite{lelay2026}.
Note also that its threshold is low because the mode sits at a small wavenumber,
where the transverse wave is weakly damped:
the $k^4$ viscous bending term is not yet dominant.

The second unstable tongue corresponds to the resonance relation $\omega_0 = \omegaL - \omegaT$, met at $k=\kmp$.
It takes place at higher wavenumbers, and thus is much more affected by bending viscosity.
Quantitatively, the transverse partner is then damped almost entirely by bending,
which is why this tongue is never observed experimentally.

These two modes exist for all forcing frequencies $\omega_0$, as can be seen on figure~\ref{fig:rescond}.

For forcing frequencies verifying $\omega_0 < 1/(4\areaadim)$, two other resonating cases exist,
corresponding to wavenumbers $k = k_{+-}^{1,2}$ for which $\omega_0 = \omegaT-\omegaL$.
These cases correspond to \textsl{super-stable} tongues,
for which the Floquet exponents have a smaller real part than in the forcing-free case.
For these frequencies, the interaction between the waves is such that any instability is forbidden,
and the coupling leads to additional mutual dissipation.
These can be seen as blue \textsl{anti-tongues} on fig.~\ref{fig:tongues_kZ}.
This was also seen in the WNL approach as a change of sign in the coupling, leading to supplementary stabilization.

Physically, what happens in an anti-tongue is that the two partners are locked together and made to share their dissipation.
The longitudinal wave, which is only damped at the rate $\muadim/2$,
is forced to drag along a transverse wave which is damped much faster,
and the pair ends up decaying at a rate close to the mean of the two.
The forcing can thus \textsl{quiet} a given deformation mode of a rivulet.

\begin{figure}[h]
     \centerline{\includegraphics[scale=1]{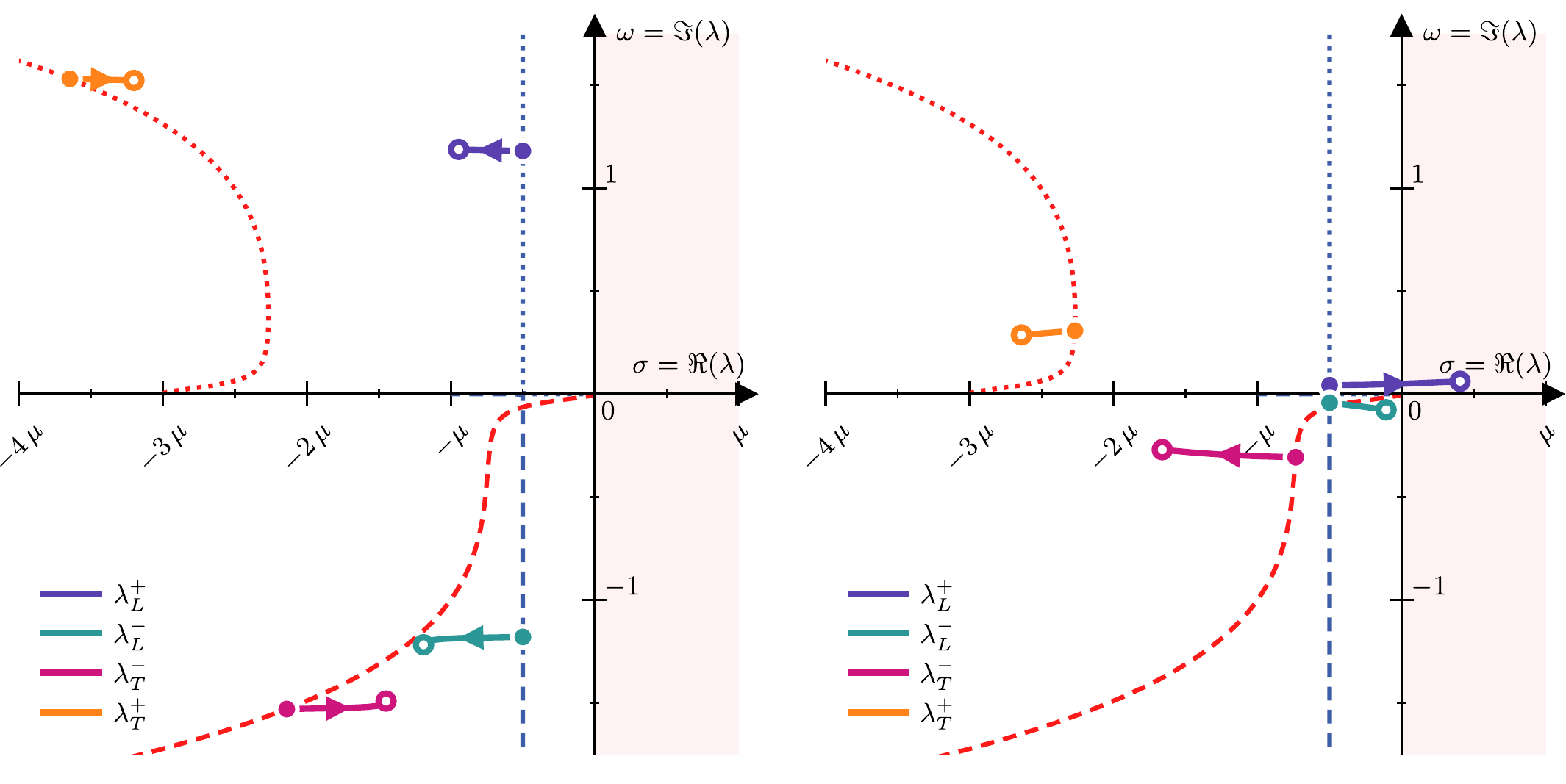}}
     \caption{
         Evolution of the Floquet exponents with the forcing for two different wavenumbers at $\omega_0=0.35$.
         The dispersion relations are plotted with the same convention as fig.~\ref{fig:disprel_TL}.
         The red shaded area represents the unstable region.
         The sum of the real part of the eigenvalues stays constant, whatever the forcing amplitude.
         (right) wavenumber $k = \kpp$, corresponding to an unstable tongue (the mode $\lambda_L^+$ crosses the imaginary axis).
         (left) wavenumber $k = \kpm^{(2)}$ corresponding to an anti-tongue (the maximum value of $\Re(\lambda)$ diminishes with the forcing).
     }
     \label{fig:sumrule}
 \end{figure}

One way to interpret these (anti-)tongues is to remark that since the trace of $\mathcal{L}(\tadim)$ does not depend on time,
the sum of the four Floquet exponents can be written
$\sum_i \Re(\lambda_i) = -(\mutotadim + \muadim)$, which is independent of the forcing.
This means that the forcing (which cannot directly amplify or damp a given mode)
redistributes dissipation among the waves.
Any mode that is destabilized by the forcing must thus be paid for by other modes being damped more strongly than they were.
Conversely, the forcing can also even out the dissipation between modes,
making the least damped one \textsl{more} damped than it was:
this is the origin of the anti-tongues discussed above.
Both situations are illustrated on figure~\ref{fig:sumrule},
at the wavenumber of an unstable tongue (right) and of an anti-tongue (left):
in both cases the four exponents move while their sum stays exactly constant.
The redistribution is moreover nearly pairwise,
each originally longitudinal mode trading damping with one originally transverse mode.

\clearpage
\subsection{Instability threshold}

For any forcing frequency $\omega_0$,
the instability is triggered above a certain forcing amplitude.
This threshold forcing amplitude depends on the frequency, but it is always finite,
because there always exists a $k$ for which the resonance relation $\omegaT+\omegaL=\omegaadim_0$ is verified.

\begin{figure}[h]
    \centerline{\includegraphics[scale=1]{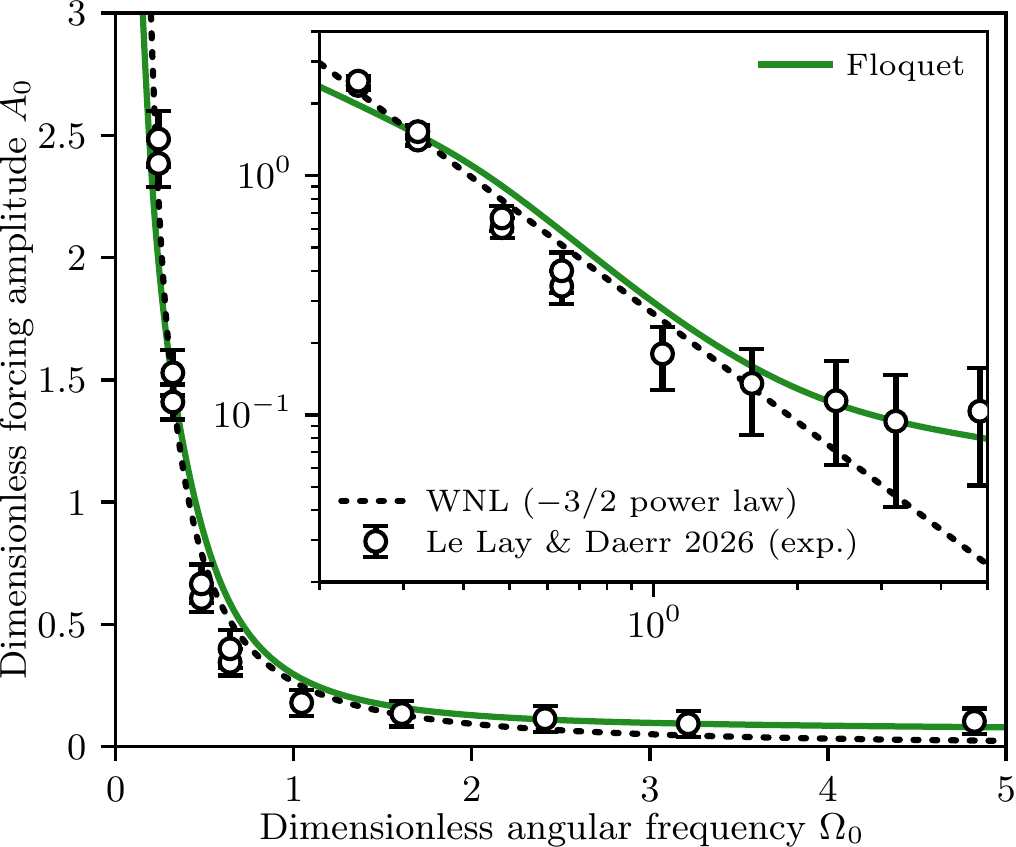}}
    \caption{
        Instability threshold: the forcing amplitude $A_0$ above which the rivulet becomes unstable
        at the resonant wavenumber $\kadim = \kpp(\omegaadim_0)$ of the first tongue, as a function of the excitation frequency.
        Green: present Floquet computation,
        dashed black: the $-3/2$ power law predicted by the weakly nonlinear analysis~\cite{lelay2026},
        circles: experimental measurements~\cite{lelay2026}.
        The inset shows the same data in logarithmic scales.
    }
    \label{fig:threshold}
\end{figure}

Investigating this amplitude in the $\omega_0 - A_0$ plane leads us to determine the threshold above which the instability triggers.
This threshold can then be compared with experiments.
We computed the threshold, and compared it with experiments and the power law found using a weakly nonlinear (WNL) expansion~\cite{lelay2026} on figure~\ref{fig:threshold}.
The discrepancy between the Floquet and WNL descriptions appears above $\omegaadim_0 \simeq 2$,
where the measured threshold stops decreasing while the $-3/2$ power law keeps going down.
Thanks to the addition of bending in the model, we recover this saturation quantitatively.
Forcing faster does excite the rivulet more efficiently, but it also selects shorter waves,
which are strongly affected by viscous bending:
past a certain frequency the second effect wins and the threshold stops diminishing.

\clearpage
\section{Unstable mode}\label{sec:mode}

\subsection{Destabilization path in the Floquet space}

\begin{figure}[h]
    \centerline{\includegraphics[scale=1]{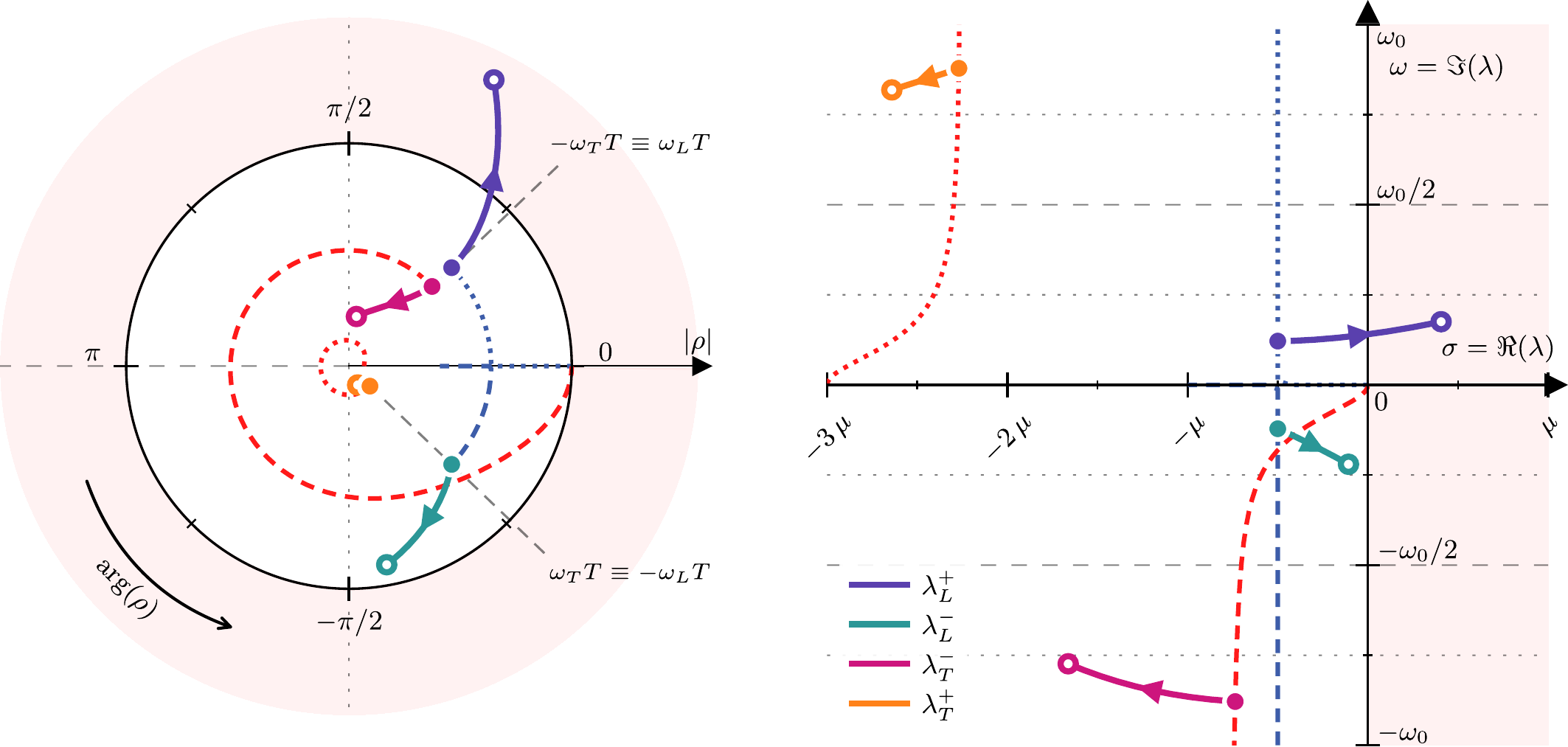}}
    \caption{
        Trajectory of the four Floquet multipliers (left) and exponents (right) as the forcing amplitude $A_0$ is increased
        from zero (filled circles) to above threshold (open circles), at the resonant wavenumber of the first tongue $k_{++}$.
        The unstable region is shaded in red: outside the unit circle on the left, right of the imaginary axis on the right.
    }
    \label{fig:findthresh}
\end{figure}

We can represent the Floquet multipliers and exponents at a given frequency,
and plot their trajectories in the complex plane as the forcing is made bigger and bigger.
This is what is done in figure~\ref{fig:findthresh},
which is the amplitude-resolved version of a vertical cut through figure~\ref{fig:tongues_kZ} at $k=k_{++}$.

We can see that one of the Floquet exponents crosses the marginal limit:
this corresponds to the unstable Floquet solution.
Note that the four real parts always add up to $-(\mutotadim+\muadim)$,
and that the evolution of the modes is pairwise
(on the rightmost graph: opposite horizontal movement for each of the pairs).
The unstable branch crosses the marginal limit away from both the real axis ($\Im\lambda = 0$, harmonic response),
and the lines $\Im\lambda = \pm\omegaadim_0/2$ (subharmonic response): the bifurcating state is therefore quasiperiodic.
Observationally, a quasi-periodic mode is a mode whose pattern \textsl{drifts},
as we now show by looking at the mode itself.

\subsection{Structure of the neutral mode at crossing}

The crossing happens when a Floquet exponent $\lambda^*$ becomes purely imaginary
(and the associated Floquet multiplier is thus of modulus one).
After the transient dies out, we then have the solution
\begin{align}\label{eq:neutralmode}
    \ket \psi = e^{i \Im(\lambda^*) \tadim} \ket{P (\tadim)} \qqtext{with} \ket{P (\tadim)} \qqtext{being ${2\pi}/{\omegaadim_0}$-periodic}
\end{align}

\begin{figure}[h]
    \centerline{\includegraphics[scale=1]{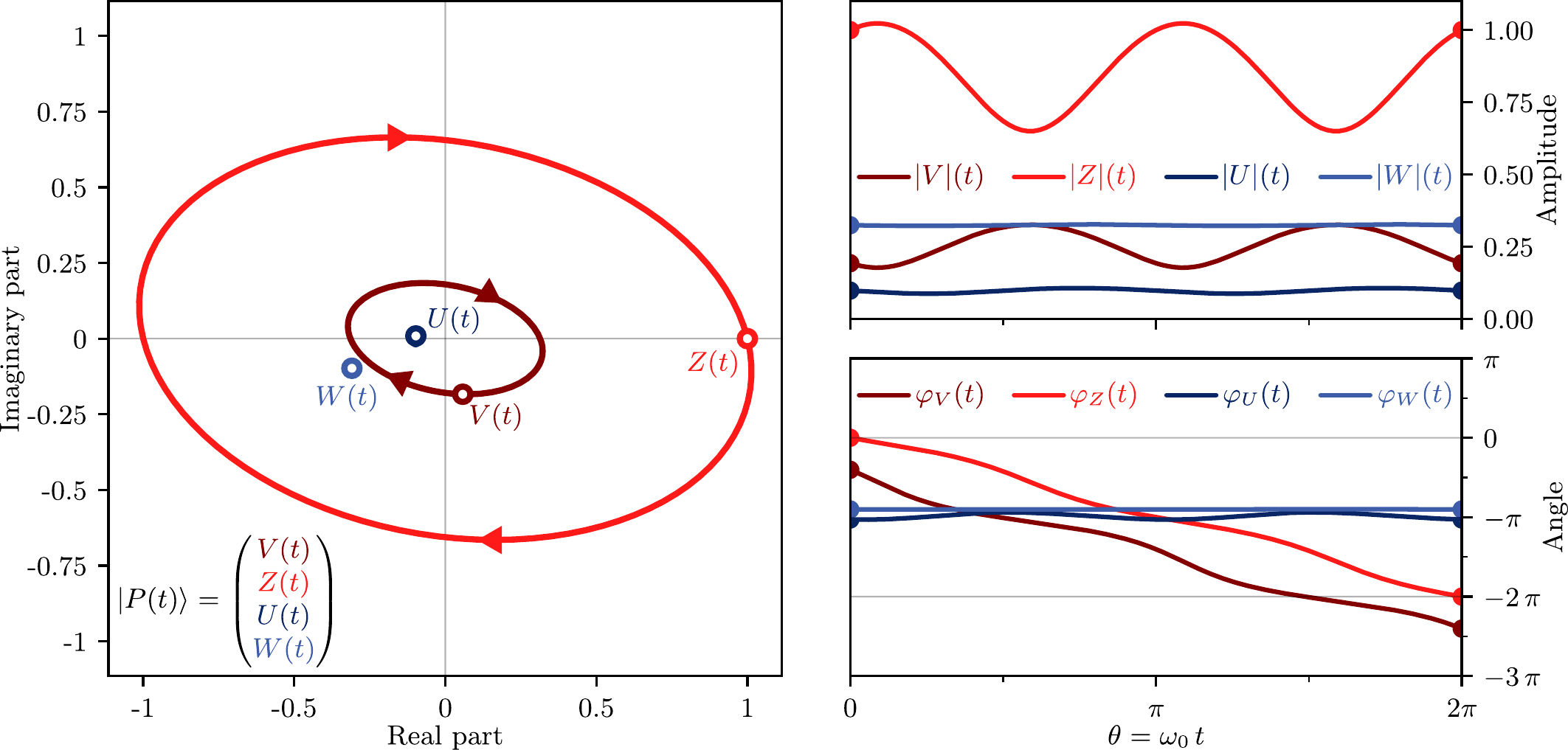}}
    \caption{
        Structure of the neutral Floquet eigenmode $\ket{P(\theta)}$ at threshold, for the first tongue.
        (left) Trajectory of the four components in the complex plane over one forcing period,
        starting from the open circles at $\theta=0$ and closing on themselves at $\theta = 2\pi$.
        (right) Modulus and argument of the same four components as a function of the phase $\theta = \omegaadim_0\tadim$ of the forcing.
        The path $Z$ (red) and the transverse velocity $V$ (dark red) wind once around the origin in the negative direction,
        which identifies them as being dominated by the harmonic $n=-1$,
        the section $W$ and the longitudinal velocity $U$ (blues) keep an almost constant argument, and are dominated by the harmonic $n=0$.
        The loops are ellipses rather than circles because of the subdominant harmonics.
    }
    \label{fig:thresholdmode}
\end{figure}

By integrating the system numerically, we can compute $\ket{P (\theta \defeq \omega_0 \tadim)}$ at threshold,
which is shown on figure~\ref{fig:thresholdmode}.
Each component of $\ket{P}$ is a complex number which returns to itself after one forcing period,
and therefore describes a closed loop in the complex plane as $\theta$ runs from $0$ to $2\pi$.

It so happens that two components of $\ket{P (\tadim)}$ keep a near constant angle ($U$ and $W$),
while two others describe a curved trajectory around the origin ($Z$ and $V$).
This is the signature of two different dominant harmonics:
a component whose phase does not rotate over one forcing period is dominated by the $n=0$ harmonic of $\ket{P}$,
while a component whose phase decreases by exactly $2\pi$ is dominated by the $n=-1$ harmonic.
The trajectories are ellipses rather than circles because of the subdominant harmonics,
which add a small counter-rotating contribution.

\begin{figure}[h]
    \centerline{\includegraphics[scale=1]{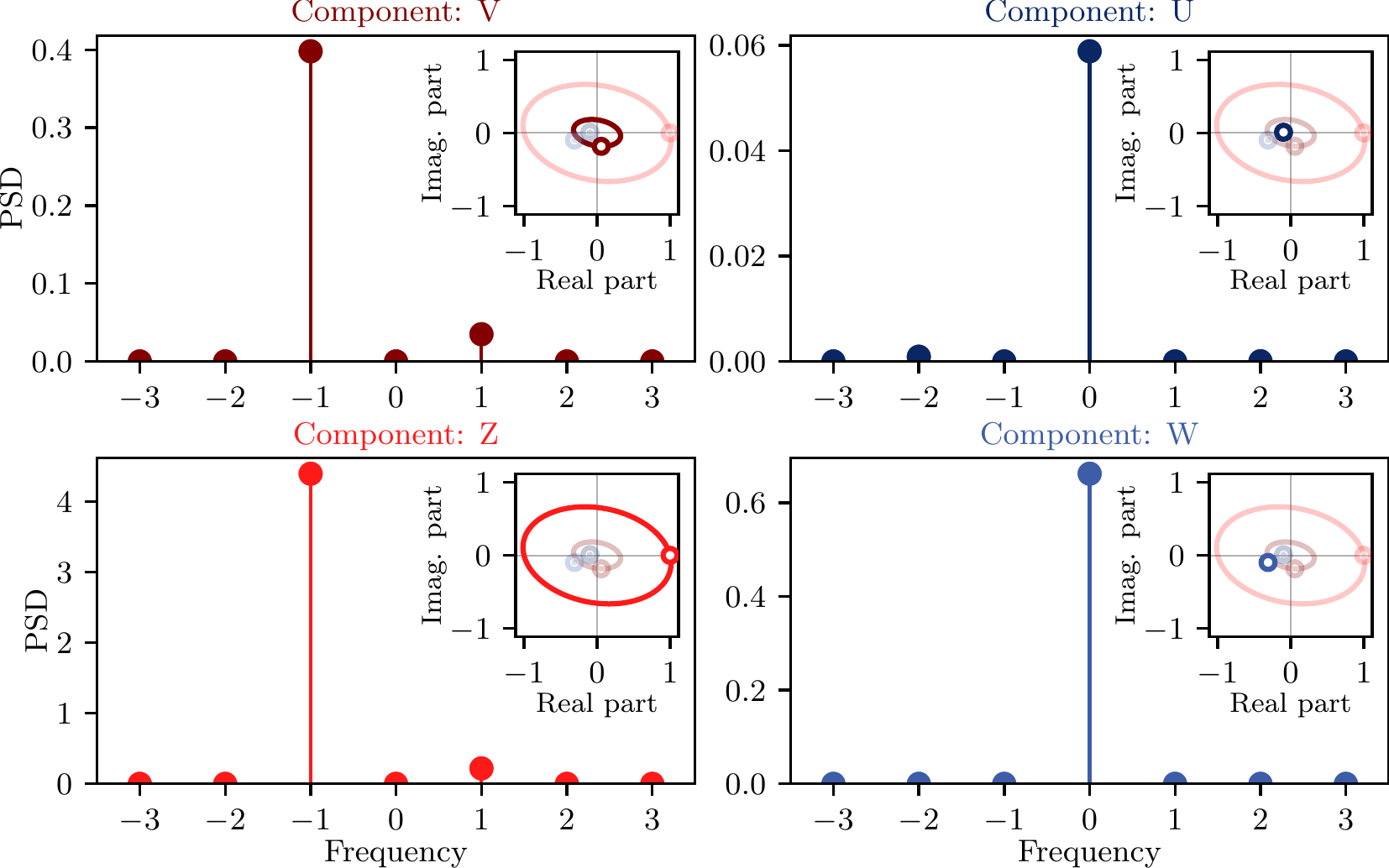}}
    \caption{
        Harmonic content of the four components of the neutral mode of figure~\ref{fig:thresholdmode}:
        power spectral density of $P_i(\theta)$ as a function of the harmonic order $n$,
        with the corresponding trajectory in the complex plane recalled as an inset.
        The spectra confirm the reading of figure~\ref{fig:thresholdmode}: $V$ and $Z$ are dominated by $n=-1$, $U$ and $W$ by $n=0$.
        The mode therefore oscillates at two distinct frequencies, $\omegaT$ for the path and $\omegaL$ for the width,
        whose sum is the forcing frequency: the triadic resonance is directly visible in the structure of the mode.
    }
    \label{fig:thresholdmode_fourier}
\end{figure}

This can be made rigorous by looking at figure~\ref{fig:thresholdmode_fourier},
which shows that the spectrum of each component is indeed dominated by a single line, at $n=-1$ for $Z$ and $V$ and at $n=0$ for $U$ and $W$.

To this level of approximation, the Floquet eigenmode can thus be written
\begin{align}\label{modestructure}
    \ket{P} (\omega_0 t) \approx \mqty( V_{-1} \, e^{-i\omega_0 t} \\ Z_{-1} \, e^{-i\omega_0 t} \\ U_0 \\ W_0 )
\end{align}
where only the first two components retain a dependence on the phase $\theta = \omegaadim_0\tadim$ of the forcing.

Note that at first sight, the structure of the neutral mode~\eqref{eq:neutralmode} seems paradoxical:
$\ket{P}$ is $2\pi/\omegaadim_0$-periodic by construction, and yet the observed signal contains two frequencies,
since $V$ and $Z$ oscillate near $\omega_T$ while $U$ and $W$ oscillate near $\omega_L \neq \omega_T$.

This paradox is solved by taking into account the structure of $\ket{P}$.
Since its components are not dominated by the same harmonic,
the two pairs oscillate at two different frequencies:
$Z \propto e^{i \qty[(\Im(\lambda^*) - \omegaadim_0) \tadim - \kadim \xadim]}$,
and $W \propto e^{i \qty[\Im(\lambda^*)  \tadim - \kadim \xadim]}$.
The triadic resonance condition evidenced in~\cite{lelay2026}, which states that the oscillation frequencies of $Z$ and $W$ must be $\omega_0$ apart,
is thus necessarily fulfilled in the Floquet framework.

\clearpage

\section{Spontaneous meandering}\label{sec:SM}

All the results of sections~\ref{sec:destab} and~\ref{sec:mode} were obtained for a rivulet which, in the absence of forcing, flows straight down.
This situation is true while the capillary Mach number $M$ stays below a critical value $M_c \defeq 1 + \muadim/\mucladim$.
When $M > M_c$, the rivulet is unstable even in the absence of forcing,
and it meanders spontaneously~\cite{daerr2011, bending}.
This meandering is most efficient for $k=k_c$,
the most unstable wavenumber for the spontaneous meandering instability.
In this case, what does adding acoustic forcing do to the rivulet?

Using the Floquet framework,
we can compute the growth rate of the most unstable mode as a function of the wavenumber for varying forcing frequency and amplitude.
We can also look at the Floquet eigenmode $\ket{P(\omega_0 t)}$ directly,
and compare the amplitude of the longitudinal wave $W_0$ and the transverse wave $Z_{-1}$,
as defined in~\eqref{modestructure}.
When the ratio $\abs{W_0}/\abs{Z_{-1}}$ is close to zero,
it means that the instability is mainly transverse and that longitudinal variations are small.
This indicates that the most unstable mode is of ``meandering'' type,
since the spontaneous meandering instability only amplifies transverse waves.
On the contrary, if this ratio is of order one, it means that the instability significantly involves
longitudinal modulations of the rivulet, and that it is of ``pearling'' type, the one studied in sections~\ref{sec:destab} and~\ref{sec:mode}.

\begin{figure}[h]
    \centerline{\includegraphics[scale=1]{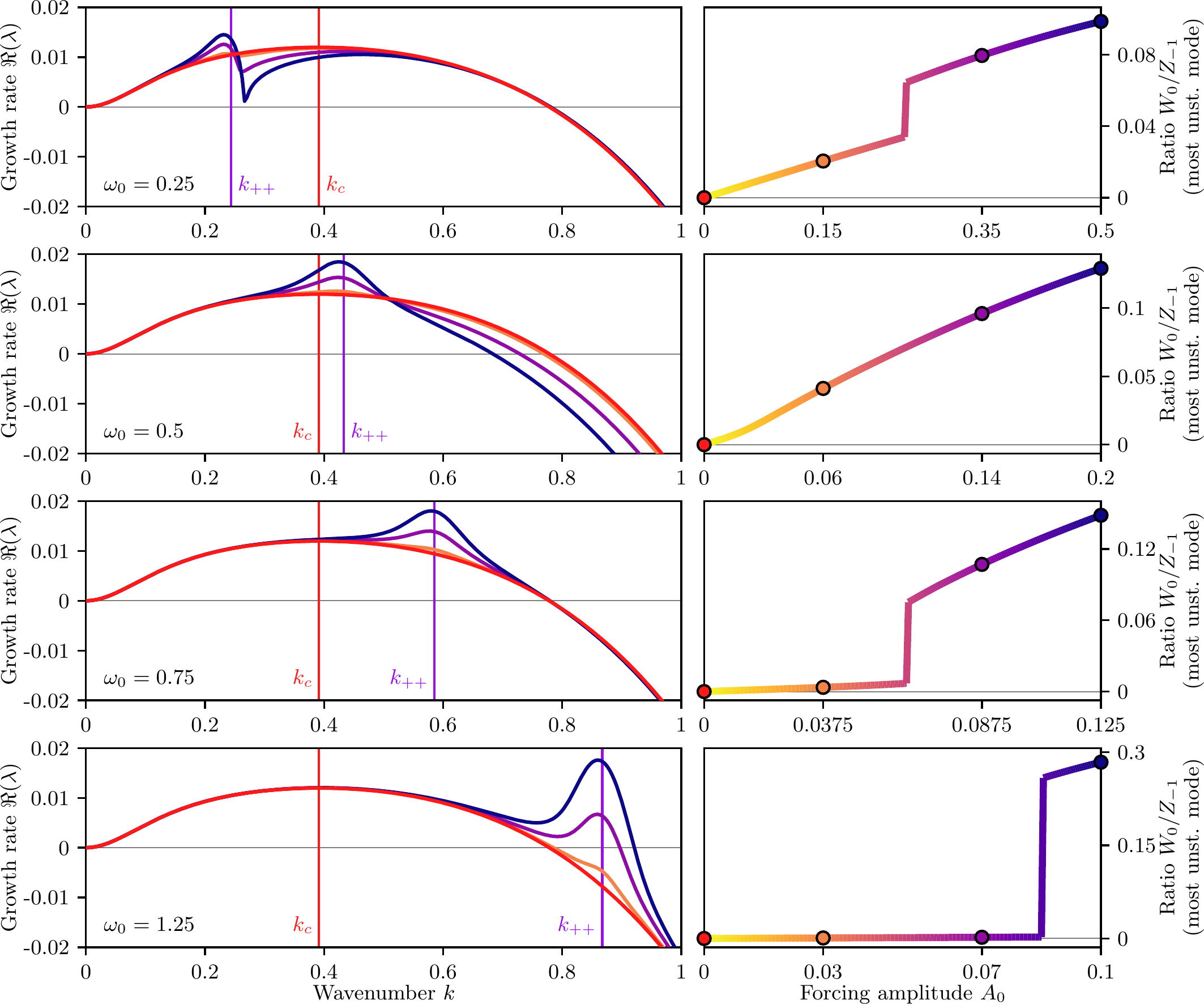}}
    \caption{
        Competition between spontaneous meandering and the forced resonance, for a rivulet above the meandering threshold ($M=1.75$).
        Each row corresponds to one excitation frequency, increasing from top to bottom.
        (left) Growth rate $\Re(\lambda)$ as a function of the wavenumber, for increasing forcing amplitudes (red to dark blue).
        The red vertical line marks the most amplified wavenumber $k_c$ of the unforced meandering instability,
        the purple one the resonant wavenumber $\kpp(\omegaadim_0)$ of the first tongue.
        (right) Ratio $W/Z$ of the most unstable mode as a function of the forcing amplitude:
        the discontinuity, when there is one, marks the amplitude at which the resonant mode overtakes the meandering one.
    }
    \label{fig:floqSM}
\end{figure}

In this section, the straight rivulet solution is thus always unstable, and we are interested in knowing which mode,
meandering or pearling, grows the fastest.
This depends on several factors, in particular the excitation frequency and amplitude, as can be seen on figure~\ref{fig:floqSM}.
In this figure we see, for different forcing frequencies (one in each row),
the growth rate of the maximally amplified mode (left column),
and the $\abs{W_0}/\abs{Z_{-1}}$ ratio at the most unstable wavenumber for increasing forcing amplitude (right column).

Looking at the left column, we can see that as the forcing is increased,
a narrow peak grows near the resonant wavenumber of the pearling instability $k_{++}$,
which moves to larger $\kadim$ as the excitation frequency is increased from top to bottom.
The two mechanisms are therefore not in competition for the same exact wavelength,
and the rivulet has to choose between two different patterns.

For all forcing frequencies, increasing the forcing amplitude also increases the components ratio.
This increase can be either continuous,
when the resonant wavenumber $k_{++}$ is close to the most spontaneously unstable wavenumber $k_c$,
or discontinuous when they are further apart.
When the jump is discontinuous, at low forcing amplitude,
the most amplified mode is the meandering one, which barely modulates the width.
Above a well defined threshold, the resonant mode takes over and $W/Z$ jumps discontinuously.

For some forcing frequencies, the growth rate curves also show that some wavenumbers can be made less unstable,
e.g. for $\omega_0=0.5$ where the high wavenumbers are stabilized by the forcing.
It is also possible to make the rivulet adopt a wavelength that is not spontaneously amplified,
provided that the forcing is strong enough (lowest row).

\begin{figure}[h]
    \centerline{\includegraphics[scale=1]{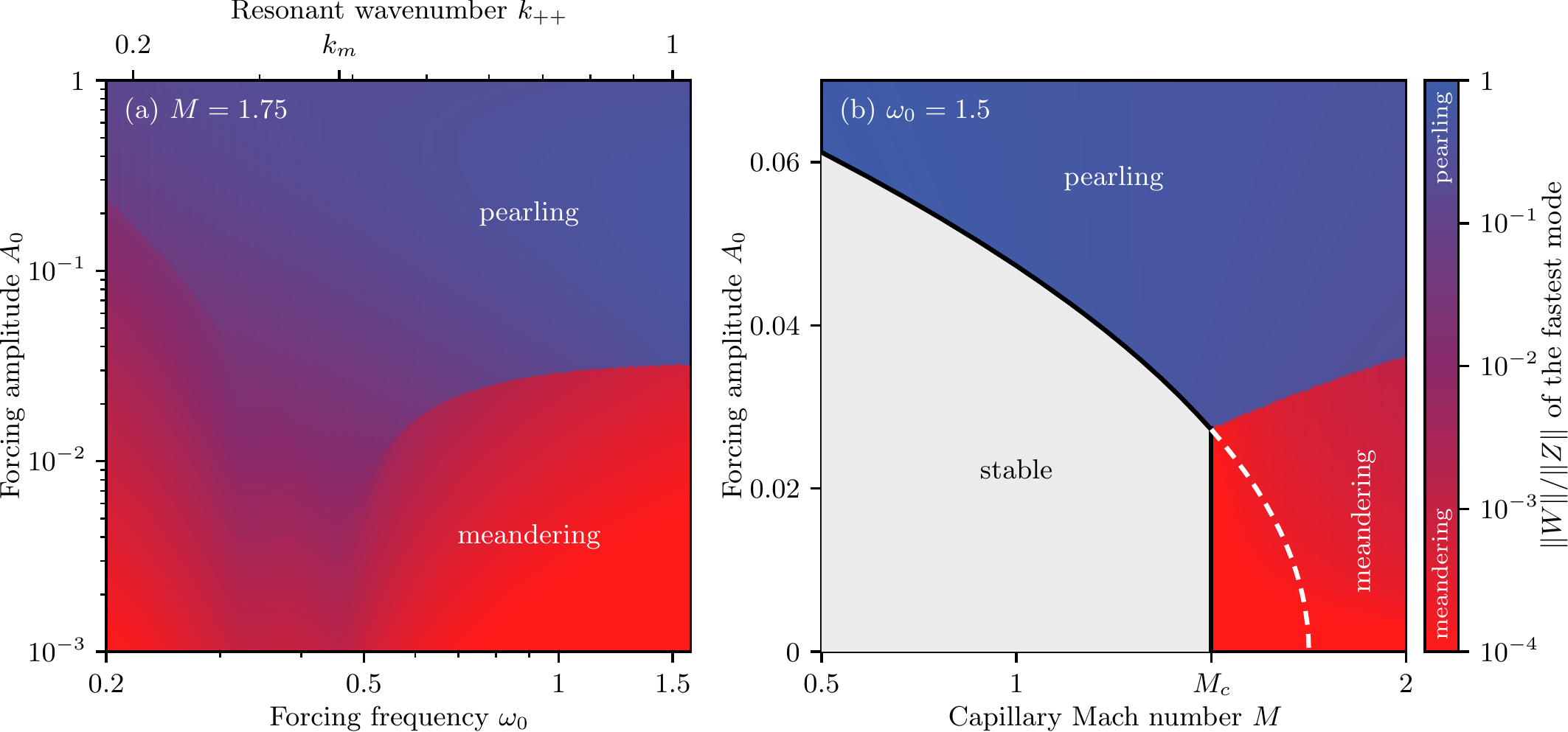}}
    \caption{
        Wave amplitude ratio $\abs{W_0}/\abs{Z_{-1}}$ at the most unstable wavenumber,
        in the frequency-amplitude plane (left),
        and the Mach number-amplitude plane (right). When the ratio is small (red),
        the instability is of meandering type, and of pearling type when it is of order one (blue).
    The white dashed line in the right plot corresponds to the analytic computation in the low viscosity limit.
    }
    \label{fig:competition}
\end{figure}

These findings are summarized in fig.~\ref{fig:competition}~(left).
When $\kpp$ is close to $k_c$, the most amplified mode goes smoothly from meandering to pearling as the amplitude increases,
while this evolution is stepwise when the two values are further apart.

For a given excitation frequency,
the amplitude threshold between the two regimes depends on the Mach number.
This is shown on figure~\ref{fig:competition}~(right).
For $M < M_c$, the rivulet is stable under a certain threshold, as seen in section~\ref{sec:destab}.
For $M > M_c$, the rivulet is subject to spontaneous meandering, and, at high enough forcing amplitude,
the pearling pattern becomes more amplified.

\section{Conclusion and perspective}\label{sec:conclu}

In this paper, we have studied the linear stability of a ``liquid rope'', a liquid rivulet in a Hele-Shaw cell,
subject to a transverse forcing that is homogeneous in space and harmonic in time.
Since the forced rivulet oscillates as a whole, its deformations are governed by linear equations with time-periodic coefficients,
which we have studied using Floquet theory.
This approach does not require the damping or the forcing to be weak,
and it applies whether or not the rivulet spontaneously meanders.

Without forcing, transverse and longitudinal waves propagate independently.
The forcing couples them, and this coupling is most effective when a triadic resonance condition
$\omegaadim_0 = \pm\omegaT\pm\omegaL$ is met.
Since the sum of the growth rates of the four modes does not depend on the forcing,
the coupling can only redistribute the damping among them.
When $\omegaadim_0 = \omegaT+\omegaL$, one mode is amplified while another one is more strongly damped,
which leads to the pearling instability observed in experiments.
When $\omegaadim_0 = \omegaT-\omegaL$, the damping rates are brought closer to one another,
and the least damped mode decays faster than it would in the absence of forcing.
We have also shown that the unstable mode is quasi-periodic.
Its path and its width oscillate at two different frequencies that are exactly $\omegaadim_0$ apart,
so that the resonance condition obtained in the WNL analysis~\cite{lelay2026} is directly contained in the structure of the Floquet mode.

The computed instability threshold agrees with the WNL prediction at low frequency,
and saturates at high frequency, in line with experimental measurements.
This saturation is caused by viscous bending:
when the excitation frequency increases, so does the resonant wavenumber,
and the damping of transverse waves due to bending grows as the fourth power of this wavenumber.
Hence viscous bending, which was first introduced to explain the wavelength selection of spontaneous meanders~\cite{bending},
is thus also needed to account for the pearling threshold.

Above the spontaneous meandering threshold, the straight rivulet is always unstable,
and the forcing determines which pattern grows the fastest.
At low forcing amplitude, the most amplified mode is a meander,
the width of which is almost constant,
and at high amplitude it is the pearling mode.
The transition from one to the other is continuous when the resonant wavenumber $\kpp$
is close to the wavenumber $k_c$ selected by spontaneous meandering.
When the two are further apart the transition is discontinuous,
and the most amplified wavelength changes abruptly at a well-defined forcing amplitude,
which depends on the excitation frequency and on the capillary Mach number.

The results presented here show several limitations.
Our analysis is linear: it does not yield the deformation amplitude at which the patterns saturate,
and cannot predict the outcome of potential nonlinear interaction between meanders and pearls when both are unstable.
In an experiment, since both instabilities are convective in the laboratory frame~\cite{lelay2025, bending},
the observed pattern also depends on the upstream noise,
and on the distance over which perturbations are amplified before leaving the forced region.
Finally, we have assumed that the menisci remain semi-circular and that their friction coefficient is constant.
Since the menisci necessarily deform at high excitation frequency/amplitude~\cite{lelay2025a},
this could affect the value of the threshold in this regime.

Finally, there are several ways in which our work could be extended.
First, the transition between meandering and pearling could be observed experimentally by setting the flow rate above the meandering threshold,
and measuring the wavelength and the width modulation of the pattern while slowly increasing the forcing amplitude.
Second, the imaginary part of the Floquet exponent at threshold gives the speed at which the pattern drifts in the laboratory frame.
The selection of this drift speed is still not understood, in particular the fact that the path modulation is stationary over a range of frequencies~\cite{lelay2025, lelay2026}.
Comparing the measured drift speed with the linear prediction would indicate whether or not this locking is a nonlinear effect.
Last, the method we used can be applied to any time-periodic forcing.
With several frequency components, different resonance conditions could be met at the same time,
in order to amplify some wavenumbers while damping others.
It would be interesting to determine whether such a forcing can suppress spontaneous meandering,
in the same way that vertical vibrations can stabilize a liquid layer placed above a gas~\cite{apffel2020}.

\paragraph{Acknowledgements} ---

\paragraph{Data availability} The data used for this study are available upon reasonable request from the authors.

\paragraph{Open access} For the purpose of Open Access,
a CC-BY public copyright licence has been applied by the authors to the present document
and will be applied to all subsequent versions up to the Author Accepted Manuscript arising from this submission.

\clearpage
\section{Supplementary material}

\begin{figure}[h]
    \centerline{\includegraphics[scale=1]{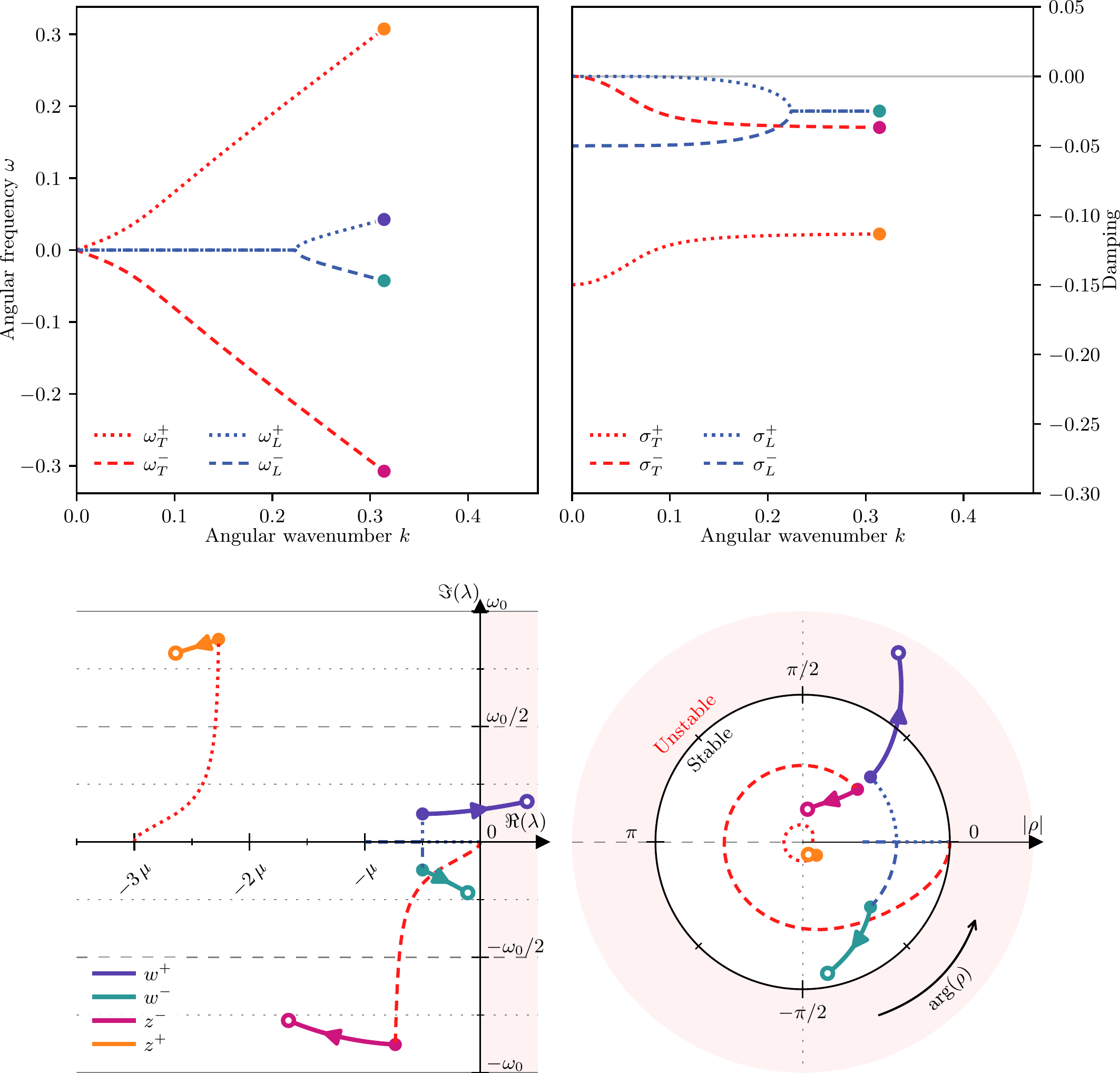}}
    \caption{
        The dispersion relations of the rivulet, seen from every angle.
        (top) Angular frequency and damping of the four branches $\lambda_{T,L}^\pm$, plotted separately for each branch
        so that the splitting of the transverse pair by the meniscus friction is visible.
        (bottom) The same information in the Floquet representation, as exponents (left) and multipliers (right),
        with the trajectory followed when the forcing is increased.
        This figure is meant as a dictionary between the two representations used in the paper.
    }
    \label{fig:disprel_everywhere}
\end{figure}

\clearpage

\subsection*{Monodromy computation and exponent unwinding}

Note that the Floquet exponents $\lambda$ are always defined up to $\pm i n_w \omegaadim_0$
where the winding number $n_w \in \mathbb{Z}$ is an integer.
This indetermination is unavoidable:
because the forcing is periodic,
the Floquet multipliers $\rho_i$ only record the phase accumulated over one period, modulo $2\pi$.
This is the exact analogue of the reduction of a wavevector to the first Brillouin zone in a periodic crystal.
Hence, when the natural frequencies of the system are greater than the half forcing frequency,
i.e. $\abs{\omega_{T,L}} > \omegaadim_0/2$,
they get wrapped around.
In order to minimize this effect, we estimate $n_w$ while computing the monodromy matrix,
by keeping track of the path of the eigenvalues in the complex plane, and unwrapping the angle when computing the exponent.

\begin{figure}[h]
    \centerline{\includegraphics[scale=1]{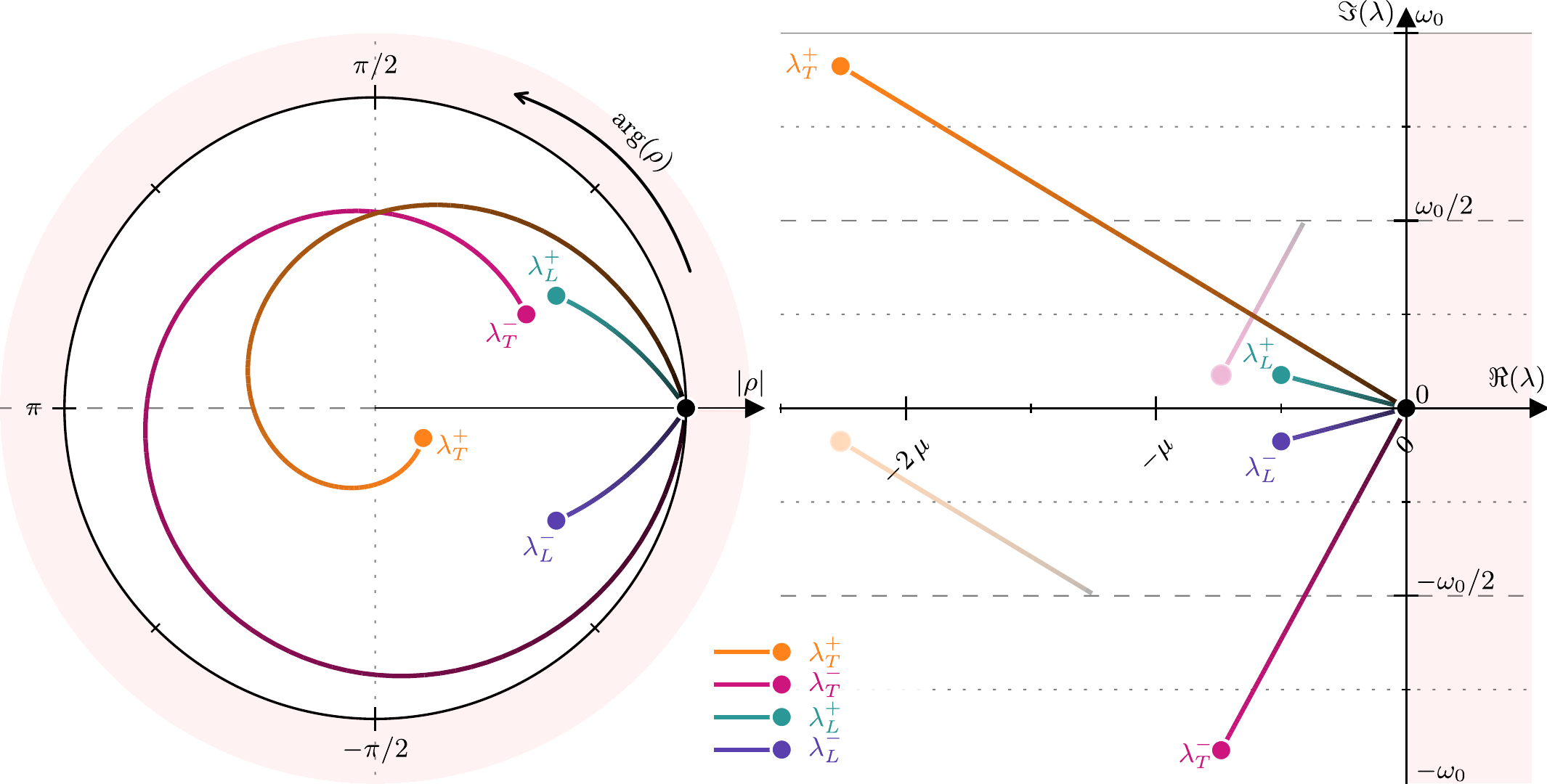}}
    \caption{
        Computation of the monodromy matrix for $\muadim = 0.05$, in the absence of forcing.
        We show the evolution of the eigenvalues of $\Phi(\tadim)$ between $\tadim=0$ (black) and $\tadim = 2\pi/\omegaadim_0$ (color).
        Initially, the eigenvalues are all $1$ and the exponents are thus $0$.
        After one period, the exponents are the $\lambda_T^\pm$ and $\lambda_L^\pm$ (since there is no forcing).
        Each trajectory corresponds to one branch, labelled by the variable it mostly excites
        ($z^\pm$ for the transverse branches, $w^\pm$ for the longitudinal ones).
        Left: Floquet multipliers. The marginal stability case is represented as a circle of unit radius,
        the red shaded area outside of it is the unstable region, which none of the branches reaches here.
        Right: Floquet exponents, obtained as $\lambda = \ln(\rho)/(2\pi/\omegaadim_0)$ with the angle unwrapped along the trajectory.
        The marginal stability limit is now the imaginary axis, and the red shaded half-plane on the right is the unstable region.
        The horizontal dashed lines at $\pm\omegaadim_0/2$ delimit the interval of frequencies that can be represented without wrapping.
    }
    \label{fig:monodromy_compute}
\end{figure}

This process can be observed on figure~\ref{fig:monodromy_compute}.
There, the forcing is switched off, so that the answer is known analytically:
each eigenvalue of $\Phi(\tadim)$ must correspond to one of the four branches of~\eqref{eq:disprel},
starting from $1$ at $\tadim=0$ and ending, after one period,
at a point whose modulus gives the attenuation and whose accumulated angle gives the frequency of the corresponding mode.
The figure is thus both an illustration of the method and a validation of the integrator.
One sees in particular that the two transverse eigenvalues (in magenta and orange)
wind by a much larger angle than the longitudinal ones (in blue and teal),
simply because $\omegaT > \omegaL$ at this wavenumber, and that the orange one has wound past $\arg\rho = \pi$:
without phase unwrapping, its exponent would be reported with a spurious shift of $\omegaadim_0$.

\end{document}